\documentclass[%
prl,
reprint,
twocolumn,
superscriptaddress,
amsmath,
amssymb,
aps,
floatfix,
]{revtex4-2}

\usepackage{graphicx}
\usepackage{dcolumn}
\usepackage{bm}
\usepackage{booktabs}
\usepackage{amsmath}
\usepackage{xcolor}
\usepackage{hyperref}

\usepackage{empheq}   
\usepackage{float} 

\begin{document}
\title{Tunable Coupling Scheme with Control-Free Coupler for Two-Qubit Gates}

\author{Luojia Xu}
\email{xulj@baqis.ac.cn}
\affiliation{Beijing Key Laboratory of Fault-Tolerant Quantum Computing, Beijing Academy of Quantum Information Sciences, Beijing 100193, China}
\affiliation{Beijing National Laboratory for Condensed Matter Physics, Institute of Physics, Chinese Academy of Sciences, Beijing 100190, China}
\affiliation{University of Chinese Academy of Sciences, Beijing 100049, China}

\author{Haifeng Yu}
\email{hfyu@baqis.ac.cn}
\affiliation{Beijing Key Laboratory of Fault-Tolerant Quantum Computing, Beijing Academy of Quantum Information Sciences, Beijing 100193, China}
\affiliation{Hefei National Laboratory, Hefei 230088, China}


\author{Xuegang Li}
\email{lixg@baqis.ac.cn}
\affiliation{Beijing Key Laboratory of Fault-Tolerant Quantum Computing, Beijing Academy of Quantum Information Sciences, Beijing 100193, China}

%

\begin{abstract}
The superconducting platform is a leading candidate for fault-tolerant quantum computing (FTQC), where tunable couplers are key to fast, high-fidelity two-qubit gates. Conventional tunable couplers require a dedicated control line, adding crosstalk, wiring and packaging complexity, and calibration overhead. Here we propose a mutual-inductance coupling model whose effective coupling is tuned by the qubit frequency rather than the coupler frequency, eliminating the coupler's control line. A simple stepwise optimization suffices to identify the controlled-Z operating point, and the simulated gate reaches a fidelity exceeding 99.99\% within 47.5 ns in the absence of decoherence. Moreover, at the decoupling point the XY coupling and the residual ZZ interaction vanish simultaneously, as required for high-fidelity single-qubit operations. The same principle further yields an XYZ line scheme whose drive coupling is also tuned by the qubit frequency. Because FTQC requires scaling to large qubit arrays under tight wiring and crosstalk budgets, this scheme provides a direct scalability advantage for large-scale superconducting processors.

\end{abstract}

\maketitle


\section{\label{sec:level1} INTRODUCTION}

Recently, superconducting quantum error correction based on the surface code has crossed the break-even point, where a logical qubit outperforms the best constituent physical qubit and the logical error rate decreases as the code size increases \cite{Google2023,Google2025,He2025}. Logical operations via lattice surgery have also been demonstrated \cite{Lacroix2025,Besedin2026,Weiping2026,wang2026}. Tunable-couplers have been central to these advances: switching the qubit-qubit coupling on enables fast, high-fidelity two-qubit gates, while
switching it off strongly suppresses residual interactions and crosstalk. 

\begin{figure*}[t]
	\includegraphics[width=1\textwidth]{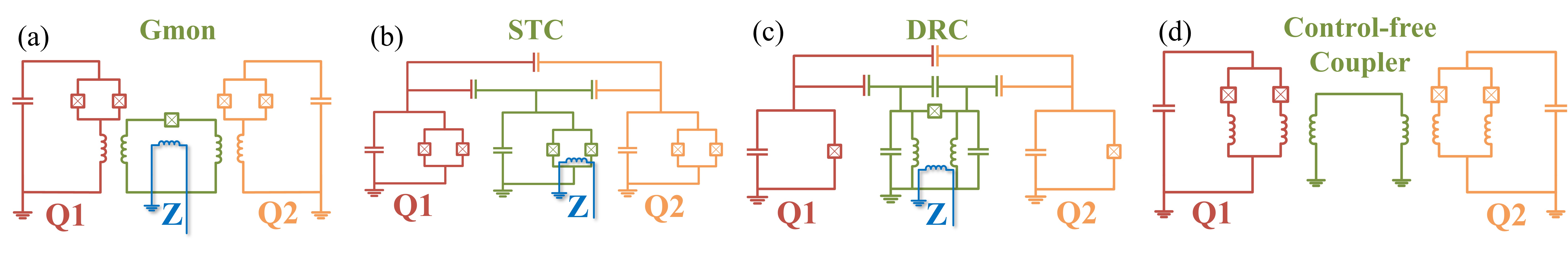}
	\caption{Equivalent circuits of four tunable-coupling schemes. The red and orange parts denote the two qubits and the green part denotes the coupler. Blue parts indicate the control line required by the couplers. The couplers are (a) an RF-SQUID (gmon), (b) a flux-tunable transmon (single-transmon-coupler, STC), (c) two resonators interconnected by a Josephson junction
	and a capacitor (double-resonator-coupler, DRC), and (d) a mutual-inductance element grounded at both ends, which requires no control line (control-free coupler).}
	\label{fig:fig1}
\end{figure*}

Tunable couplings between superconducting qubits are realized in two ways: inductive (magnetic) coupling \cite{gmon_e0,gmon_e1,Roushan2017a,doi:10.1126/science.ade6219,Niu2023} and capacitive (electric) coupling \cite{TB0,TB1,PhysRevA.96.062323,marinelli2023dynamicallyreconfigurablephotonexchange,PhysRevApplied.12.054023,PhysRevApplied.10.054062,arute2019quantum,Li2020,PhysRevX.11.021058,PhysRevApplied.15.064063,PRXQuantum.4.010314,n86s-2b88,PhysRevA.102.022619,FTF,PhysRevApplied.18.034038,PhysRevApplied.19.064043,PhysRevApplied.22.024057,l8tq-7sb3,Kubo_2023,PhysRevX.14.041050,inoue2026parametricallydriveniswapgate}. FIG.~\ref{fig:fig1}(a) shows a typical example of the former, the gmon architecture \cite{gmon_e0,gmon_t}. By exploiting the RF-SQUID as a flux-tunable inductor, gmon achieved continuous tuning of the coupling strength between two qubits, achieving an on/off ratio exceeding 1000. FIG.~\ref{fig:fig1}(b) shows a typical example of the latter, the single-transmon-coupler (STC) architecture. By tuning the frequency of the STC, the qubit-qubit coupling strength is modulated via a combination of direct capacitive interaction and indirect virtual interaction mediated by the STC, enabling continuously tunable coupling from positive to negative\cite{PhysRevApplied.10.054062,PhysRevApplied.15.064063}.

A key challenge for fault-tolerant quantum computing (FTQC) is to scale up superconducting processors without degrading qubit performance. Reducing the number of control lines is a direct route to this goal, since fewer lines decrease crosstalk, simplify wiring and packaging, reduce the calibration overhead, and thus improve scalability. The double-resonator-coupler (DRC) \cite{PhysRevA.109.012601,doi:10.7566/JPSJ.95.074301} scheme was proposed precisely for this purpose. However, in the original DRC scheme, a viable two-qubit gate protocol has not yet been proposed. Subsequently, a modified DRC architecture integrating a Josephson junction was proposed \cite{jin2026doubleresonatorcouplerhighfidelitytwoqubit}, as shown in FIG.~\ref{fig:fig1}(c). By tuning the flux of the DRC, this design can realize fast controlled-Z (CZ) gates with high fidelity. This approach, however, still requires an additional control line for the coupler.

In this work, we propose a novel tunable coupling scheme based on mutual inductive coupling that requires no additional control line for the coupler, as illustrated in FIG.~\ref{fig:fig1}(d). Tuning the frequency of one qubit modulates the mutual inductance to the coupler and consequently modulates the qubit–qubit coupling. The decoupling point can be realized where the XY coupling and the residual ZZ interaction are all suppressed to zero simultaneously. We develop an equivalent-circuit model for this control-free coupler scheme, analyze the effective coupling strength under the harmonic approximation, and demonstrate a CZ gate using QuTiP simulations. We further employ exact diagonalization to characterize the nonlinear circuit. In addition, we present a novel XYZ line driving architecture \cite{Manenti2021,EP3966751,hu2026resonantsinglequbitgatestransverse}, in which the drive coupling to the qubit is modulated by the qubit frequency. These two mutual inductance coupling architectures provide a promising route toward scalable superconducting quantum processors.

\section{\label{sec:level2} THE CONTROL-FREE COUPLER ARCHITECTURE}

\begin{figure}[t]
	\includegraphics[width=0.95\columnwidth]{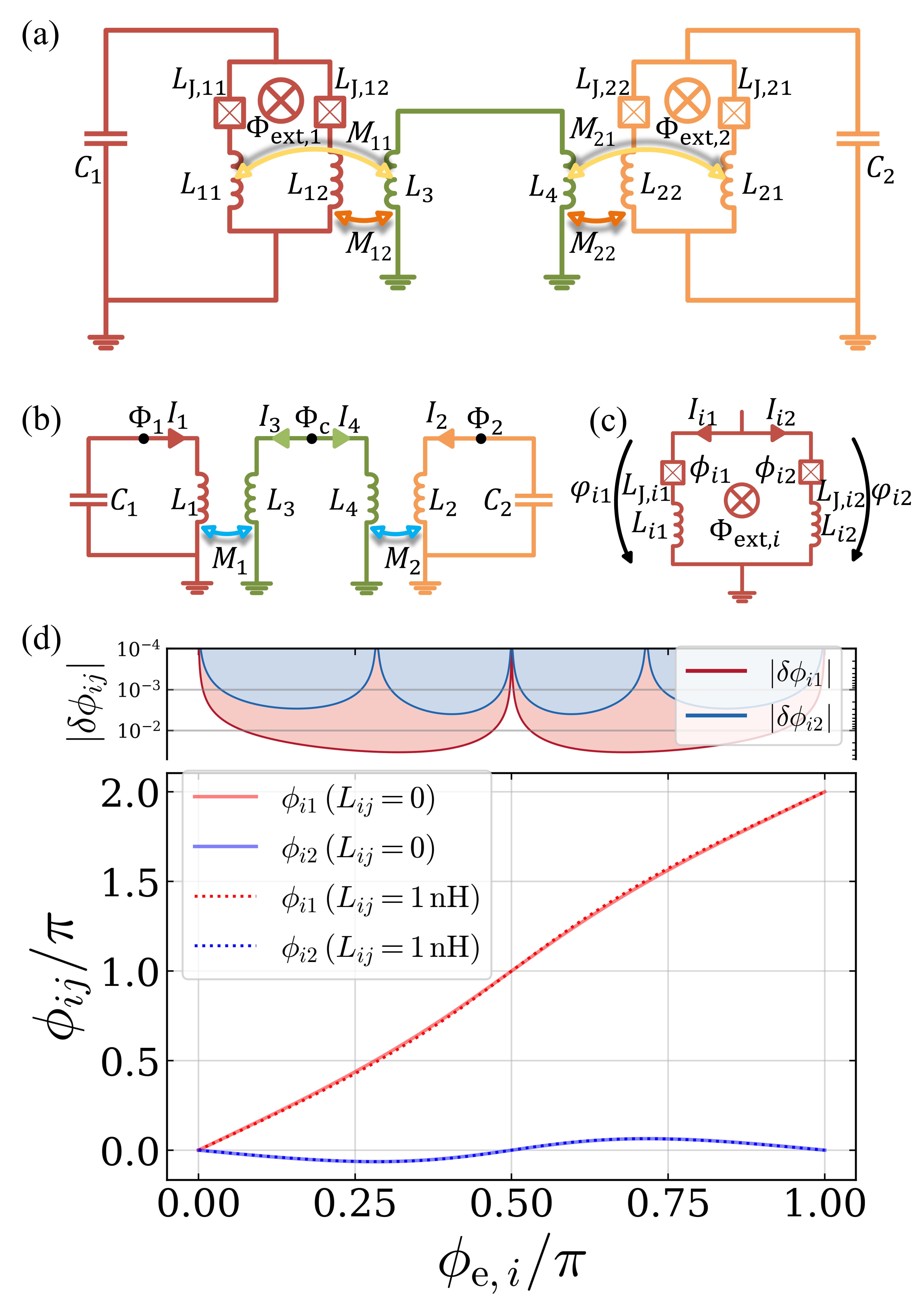}
	\caption{(a) Equivalent circuit of the control-free coupler. For each qubit $i$ (\(i=1,2\)), \(C_{i}\) and \(\Phi_{\mathrm{ext},i}\) denote its capacitance and external flux, while \(L_{\mathrm{J},ij}\), \(L_{ij}\), and \(M_{ij}\) are the Josephson inductance, trace inductance, and mutual inductance of its $j$-th (\(j=1,2\)) SQUID branch, respectively. \(L_{3}\) and \(L_{4}\) are the inductances of the coupler. (b) Equivalent linear circuit in the harmonic approximation at given $\Phi_{\mathrm{ext},i}$. Each SQUID loop is replaced by its effective inductance $L_{i}$, and the two branch mutual inductances are combined into one effective mutual inductance $M_{i}$. $\Phi_{i}$, $I_{i}$ denote the node flux, and current of the qubit $i$, and $\Phi_{\mathrm{c}}$, $I_{3}$ and $I_{4}$ denote those of the coupler. (c) SQUID loop of qubit $i$. $I_{ij}$, $\phi_{ij}$ and $\varphi_{ij}$ denote the current, Josephson phase and the total reduced flux of the SQUID branch $j$. (d) Josephson phases $\phi_{ij}/\pi$ as a function of
	$\phi_{\mathrm{e},i}/\pi$ with $L_{ij}=1\,\mathrm{nH}$ (dots) and $L_{ij}=0$ (solid lines), where red (blue) denotes $j=1$ ($j=2$). The top panel shows the phase deviation $|\delta\phi_{ij}|=|\phi_{ij}(L_{ij}=1\,\mathrm{nH})-\phi_{ij}(L_{ij}=0)|$ on a logarithmic scale. The maximum deviations are $3.4\times10^{-2}$ rad for $j=1$ and $4.0\times10^{-3}$ rad for $j=2$.}
	\label{fig:fig2}
\end{figure}

The equivalent circuit model of the control-free coupler scheme is shown in FIG.~\ref{fig:fig2}(a), consisting of two frequency-tunable transmon qubits (red and orange) and a mutual-inductance coupler (green) formed by two series
inductances $L_3$ and $L_4$ whose outer ends are shorted to ground. Each qubit $i$ consists of a shunt capacitance $C_{i}$ and a SQUID loop threaded by the external flux $\Phi_{\mathrm{ext},i}$ and the loop is formed by two parallel branches, each branch $j$ containing a Josephson junction in series with a trace inductance $L_{ij}$ ($i,j=1,2$). The qubit frequency is a periodic function of the external flux $\Phi_{\mathrm{ext},i}$, with period $\Phi_{0}$ where $\Phi_0=h/2e$ is the magnetic flux quantum. The coupler is mutually coupled to the $j$th branch of the $i$th qubit through the mutual inductance $M_{ij}$
($i,j=1,2$). The total mutual inductance is the sum of the two branches' contributions.

To obtain a physically transparent form of the effective coupling strength, we adopt the harmonic approximation. The resulting equivalent linear circuit is shown in FIG.~\ref{fig:fig2}(b). Each qubit is modeled by its capacitance $C_{i}$ and effective inductance $L_{i}$, and couples to the mutual-inductance coupler through $M_{i}$. Here, we describe the SQUID loop using a single effective inductance:
\begin{equation}
L_{i}=\frac{(L_{\mathrm{J},i1}+L_{i1})(L_{\mathrm{J},i2}+L_{i2})}{L_{\mathrm{J},i1}+L_{i1}+L_{\mathrm{J},i2}+L_{i2}},
\label{eqL}
\end{equation}
where $L_{\mathrm{J},ij}=L_{\mathrm{J},ij}^{\min}/\cos\phi_{ij}$ denotes the Josephson inductance of the $j$th junction within the SQUID loop of the $i$th qubit, $\phi_{ij}$ is the
Josephson phase of that junction, and $L_{\mathrm{J},ij}^{\min}\equiv L_{\mathrm{J},ij}(\phi_{ij}=0)=\hbar/(2eI_{\mathrm{c},ij})$ gives its zero-phase value, with $I_{\mathrm{c},ij}$ being the corresponding critical current. 

Since the two branches share the same node flux $\Phi_{i}$, they carry currents in inverse proportion to their inductances. The effective mutual inductance is therefore given by the current-weighted average of the two branch contributions:
\begin{equation}
M_{i}=\frac{M_{i1}(L_{\mathrm{J},i2}+L_{i2})+M_{i2}(L_{\mathrm{J},i1}+L_{i1})}{L_{\mathrm{J},i1}+L_{i1}+L_{\mathrm{J},i2}+L_{i2}}.
\label{eqM}
\end{equation}
Among these parameters, only the Josephson inductances \(L_{\mathrm{J},ij}\) depend on the external flux $\Phi_{\mathrm{ext},i}$ through the Josephson phases \(\phi_{ij}\), while the mutual inductances $M_{ij}$, the trace inductances $L_{ij}$, and the minimum Josephson inductances $L_{\mathrm{J},ij}^{\min}$ are all fixed by the device design. Therefore, we can tune the relative weights of the two numerator terms through external flux $\Phi_{\mathrm{ext},i}$. Because the two terms can take opposite signs, this mechanism enables destructive cancellation of the contributions from the two SQUID branches. For an appropriately chosen mutual-inductance ratio $\mu_{i}=M_{i2}/M_{i1}$ and trace inductances $L_{ij}$, there exists at least one flux bias within a half period of the external flux at which the two terms are equal in magnitude and opposite in sign, so that $M_{i}=0$.

We now derive the effective qubit-qubit coupling strength in the harmonic
approximation. For the equivalent linear circuit of FIG.~\ref{fig:fig2}(b), where $\Phi_1$ and $\Phi_2$ are the node fluxes of the two qubits, $\Phi_{\mathrm{c}}$ is the coupler node flux, and $I_1, I_2, I_3, I_4$ are the currents flowing through $L_1, L_2, L_3, L_4$, respectively. The circuit equations read:
\begin{equation}
\begin{cases}
\Phi_{1} = L_{1}I_{1} + M_{1}I_{3} \\
\Phi_{2} = L_{2}I_{2} + M_{2}I_{4} \\
\Phi_{\mathrm{c}} = M_{1}I_{1} + L_{3}I_{3} = M_{2}I_{2} + L_{4}I_{4} \\
I_{3} = -I_{4}
\end{cases}.
\end{equation}
The above set of equations allows us to eliminate the coupler-related terms, leaving only the two qubits to be considered:
\begin{equation}
\left(
\begin{array}{l}
\Phi_{1} \\
\Phi_{2} 
\end{array}
\right)
=\mathcal{L}
\left(
\begin{array}{l}
I_{1} \\
I_{2} 
\end{array}
\right),
\end{equation}
where $\mathcal{L}$ is the inductance matrix written as:
\begin{equation} \label{eq1}
\mathcal{L}=
\begin{pmatrix}
L_{1}-\dfrac{M_{1}^{2}}{L_{\mathrm{c}}} & \dfrac{M_{1}M_{2}}{L_{\mathrm{c}}} \\[6pt]
\dfrac{M_{1}M_{2}}{L_{\mathrm{c}}} & L_{2}-\dfrac{M_{2}^{2}}{L_{\mathrm{c}}}
\end{pmatrix},
\end{equation}
and $L_{\mathrm{c}}=L_{3}+L_{4}$ is the total inductance of the coupler. This inductance matrix is equivalent to a circuit model of two LC resonant circuits coupled directly through the mutual inductance. The diagonal elements and off diagonal elements of the inductance matrix are defined as the effective inductances, and the effective mutual inductances, respectively:

\begin{equation} \label{eqMeff}
\begin{cases}
L_{1,\mathrm{eff}}=L_{1}-\dfrac{M_{1}^{2}}{L_{\mathrm{c}}},\\[10pt]
L_{2,\mathrm{eff}}=L_{2}-\dfrac{M_{2}^{2}}{L_{\mathrm{c}}},\\[10pt]
M_{\mathrm{eff}}=\dfrac{M_{1}M_{2}}{L_{\mathrm{c}}}.
\end{cases}
\end{equation}

The qubit-qubit interaction Hamiltonian can be described as:
\begin{equation}
	H_{\mathrm{int}}=\hbar g\,(\hat a_1^\dagger+\hat a_1)(\hat a_2^\dagger+\hat a_2),
\end{equation}
where $\hat{a}_{i}$ and $\hat{a}_{i}^\dagger$ ($i=1,2$) are the annihilation and
creation operators of the $i$th qubit, respectively. The coupling strength is determined by the effective mutual inductance via:
\begin{equation}
	\hbar g=-\frac{M_{\mathrm{eff}}}{\Delta}\Phi_{\mathrm{zpf},1}\Phi_{\mathrm{zpf},2}
	\label{eq2},
\end{equation}
with $\Delta=L_{1,\mathrm{eff}}L_{2,\mathrm{eff}}-M_{\mathrm{eff}}^2$, $\Phi_{\mathrm{zpf},i}=\sqrt{\hbar/(2C_{i}\omega_{i})}$, ($i=1,2$), and $\omega_{1}=1/\sqrt{(L_{1,\mathrm{eff}}-M_{\mathrm{eff}}^2/L_{2,\mathrm{eff}})C_{1}}$, $\omega_{2}=1/\sqrt{(L_{2,\mathrm{eff}}-M_{\mathrm{eff}}^2/L_{1,\mathrm{eff}})C_{2}}$. From Eqs.~(\ref{eqM}), (\ref{eq1}), (\ref{eqMeff}), and (\ref{eq2}), we obtain that the coupling strength $g$ is a function of the Josephson phases $\phi_{ij}$, or, more intuitively, of the reduced flux $\phi_{\mathrm{e},i}=\pi\Phi_{\mathrm{ext},i}/\Phi_0$. A full derivation is provided in the Supplemental Material.

At this point, all we need is to be able to precisely establish the relationship between $\phi_{ij}$ and $\phi_{\mathrm{e},i}$. The SQUID loop of qubit $i$ consists of two parallel branches that carry currents $I_{ij}=I_{\mathrm{c},ij}\cdot \sin{\phi_{ij}} \ (j=1,2)$, as shown in FIG.~\ref{fig:fig2}(c). The total reduced flux of that branch is denoted by $\varphi_{ij}$. At the equilibrium point, the two Josephson phases in the $i$th SQUID loop
satisfy \cite{SQUIDhandbook}:
\begin{equation}
\left\{
\begin{aligned}
&\overbrace{\Big(\phi_{i1}+\frac{L_{i1}}{L_{\mathrm{J},i1}^{\min}}\sin\phi_{i1}\Big)}^{\varphi_{i1}}
-\overbrace{\Big(\phi_{i2}+\frac{L_{i2}}{L_{\mathrm{J},i2}^{\min}}\sin\phi_{i2}\Big)}^{\varphi_{i2}} \\
& \qquad \qquad \qquad \qquad =2n\pi+2\phi_{\mathrm{e},i} \qquad n\in \mathbb{Z}\\
&I_{\mathrm{c},i1}\sin\phi_{i1}+I_{\mathrm{c},i2}\sin\phi_{i2}=0
\end{aligned}
\right.
\label{eq:phase}
\end{equation}
Solving Eq.~(\ref{eq:phase}) numerically gives \(\phi_{i1}\) and \(\phi_{i2}\) at any reduced flux \(\phi_{\mathrm{e},i}\). These values determine the Josephson inductances \(L_{\mathrm{J},ij}=L_{\mathrm{J},ij}^{\min}/\cos\phi_{ij}\) and, consequently, the coupling strength $g$ (see the Supplemental Material for details).

\begin{figure}[!h]
	\includegraphics[width=1\columnwidth]{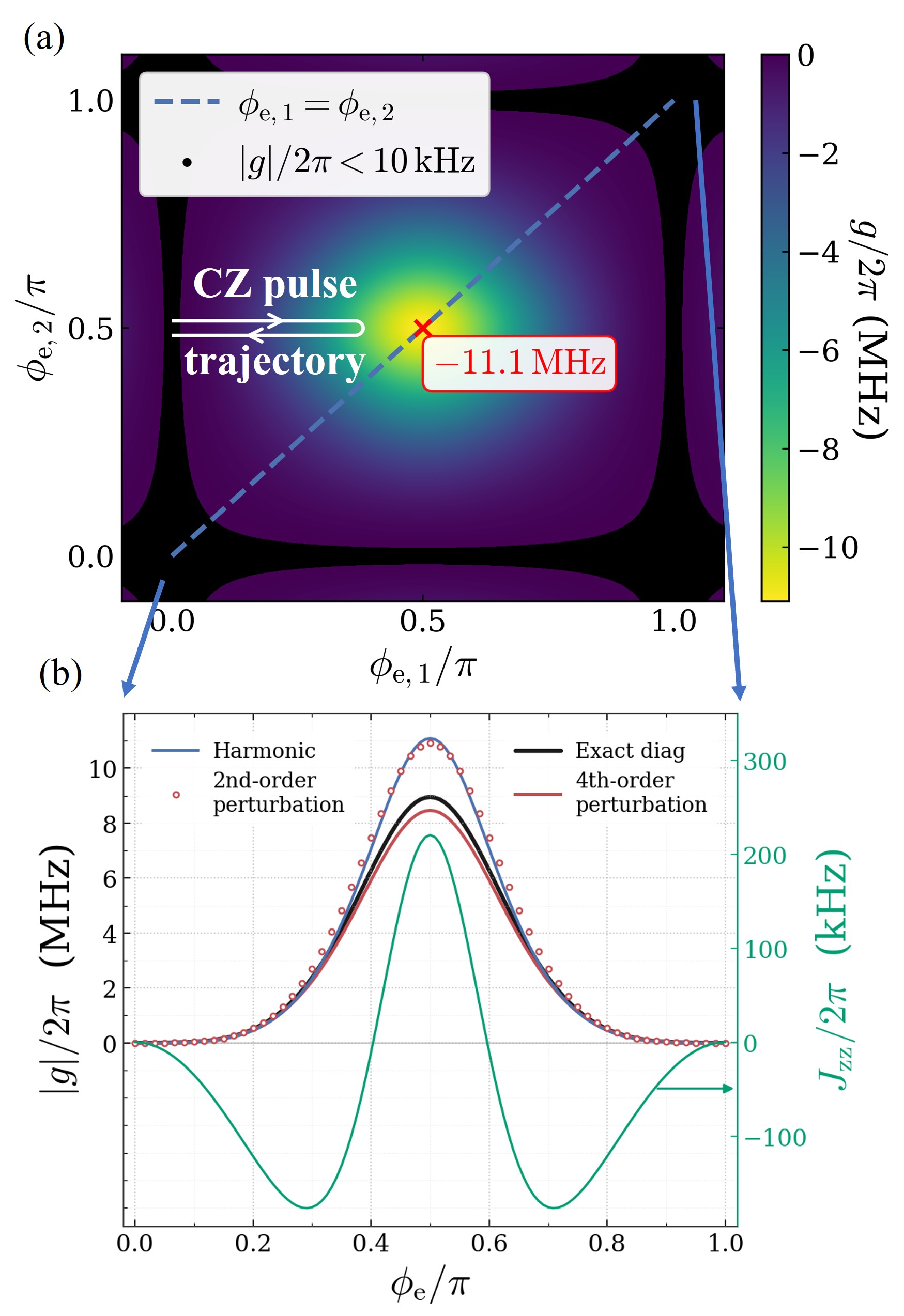}
	\caption{(a) Effective coupling strength $g/2\pi$ versus the reduced external fluxes $\phi_{\mathrm{e},1}$ and $\phi_{\mathrm{e},2}$ of the two qubits. The black region indicates values with $|g|/2\pi<10$~kHz. (b) Effective coupling strength $|g|/2\pi$ (left axis) and residual ZZ coupling $J_{\mathrm{zz}}/2\pi$ (green, right axis) versus $\phi_{\mathrm{e}}/\pi$ for two identical qubits, both with flux $\phi_{\mathrm{e}}$. Blue solid: harmonic approximation, evaluated along the blue dashed line $\phi_{\mathrm{e},1}=\phi_{\mathrm{e},2}=\phi_{\mathrm{e}}$ in (a); red circles: second-order perturbation; red solid: fourth-order perturbation; black solid: exact diagonalization.}
	\label{fig:fig3}
\end{figure}

For $L_{\mathrm{J},i1}^{\min}=60$~nH and $L_{\mathrm{J},i2}^{\min}=12$~nH $(i=1,2)$, FIG.~\ref{fig:fig2}(d) compares the Josephson phases obtained with $L_{ij}=1$~nH and with $L_{ij}=0$. The top panel shows, on a logarithmic scale, the deviation of the Josephson phases, i.e., the difference between the phases obtained with $L_{ij}=1\,\mathrm{nH}$ and those obtained with $L_{ij}=0$. The deviation maximum is only $3.4\times10^{-2}$~rad for $j=1$ and $4.0\times10^{-3}$~rad for $j=2$. In our parameter regime, the trace inductance $L_{ij}$ modifies the Josephson phases only negligibly, while still appreciably affecting the qubit frequency through the effective inductance $L_{i}$ and affecting the coupling strength through the mutual inductance $M_{i}$. 


In practice, the mutual inductances are related to the trace inductances \(L_{ij}\) and the coupler inductances via the magnetic coupling coefficients: \(M_{1j}=k_{1j}\sqrt{L_{1j}L_{3}}\) for qubit 1 and \(M_{2j}=k_{2j}\sqrt{L_{2j}L_{4}}\) for qubit 2 (\(j=1,2\))~\cite{TunableResonator}. In our work, we fix all \(L_{ij}\), \(L_{3}\), and \(L_{4}\) to 1 nH and tune the mutual-inductance ratio \(\mu_{i}=M_{i2}/M_{i1}\) by varying \(k_{ij}\), with maximum of \(k_{ij}\) being 0.7. We select the decoupling bias at the highest point of the qubit energy spectrum (\(\phi_{\mathrm{e},i}=n\pi\), \(n\in\mathbb{Z}\)), which requires a negative \(\mu_{i}\). This value of \(\mu_{i}\) is determined by scanning its value until the effective coupling vanishes at the decoupling bias. With $C_{i}\sim65$~fF, the effective coupling strength evaluated from Eq.~(\ref{eq2}) is plotted in FIG.~\ref{fig:fig3}(a) as both qubits are tuned continuously from the highest point of the energy spectrum ($\phi_{\mathrm{e},i}=0$) to the lowest point ($\phi_{\mathrm{e},i}=0.5\pi$), and then back to the highest point ($\phi_{\mathrm{e},i}=\pi$). The black region indicates coupling values below 10 kHz. This scheme enables the coupling to be switched off while both qubits stay near their upper sweet spots (the highest point of the qubit energy spectrum), where favorable coherence properties are maintained.

We also consider the nonlinearity of the circuit model. Eq.~(\ref{eq2}) gives the harmonic (leading-order) result. Following the method in Ref.~\cite{gmon_t}, we exact-diagonalize the full Hamiltonian and extract the qubit-qubit coupling strength $\hbar g=(E_{+}-E_{-})/2$, where $E_{\pm}$ are the energies of the two single-excitation eigen-states, with the two qubits identical. The effective coupling is also obtained numerically via second- and quartic-order perturbative treatments of the nonlinearity. FIG.~\ref{fig:fig3}(b) compares the harmonic, perturbative, and exact diagonalization results. The maximum effective coupling from exact diagonalization is approximately 19\% lower than the harmonic prediction, whereas the two harmonic estimates — from perturbation theory and from Eq.~(\ref{eq2}) — agree within less than 0.5 MHz. In addition, the residual ZZ interaction is strongly suppressed to zero at the XY decoupling point, as shown in
FIG.~\ref{fig:fig3}(b), which creates favorable conditions for
high-fidelity single-qubit gates. Full details of the exact-diagonalization and perturbative calculations are provided in the Supplemental Material.

Finally, we characterize the CZ gate of this new architecture using QuTiP \cite{qutip5} simulations, adopting the coupling strength $g$ obtained from FIG.~\ref{fig:fig3}(a). We consider two identical frequency-tunable transmon qubits with tunable frequencies spanning 4.612 GHz to 5.789 GHz and $E_{\mathrm{C}}/2\pi=300$~MHz, where $E_{\mathrm{C}}$ is the charging energy. A tanh flat-top pulse modulates the frequency of the first qubit, while the second qubit remains fixed at its lower sweet spot (\(\phi_{\mathrm{e},2}=0.5\pi\)) for the entire sequence. The corresponding CZ-gate trajectory for this tanh flat-top pulse is shown by the white solid line with arrows in FIG.~\ref{fig:fig3}(a). The pulse is calibrated by a stepwise (greedy) optimization, with no global search. We first optimize the flux-bias operating point, and then the two pulse parameters. This yields a $47.5$-ns CZ gate with a process fidelity exceeding $99.99\%$ in the absence of decoherence (see the Supplemental Material for further details).

\section{\label{sec:level3} MUTUAL INDUCTANCE COUPLING TO AN XYZ LINE}

\begin{figure}[htbp]
\includegraphics[width=1\columnwidth]{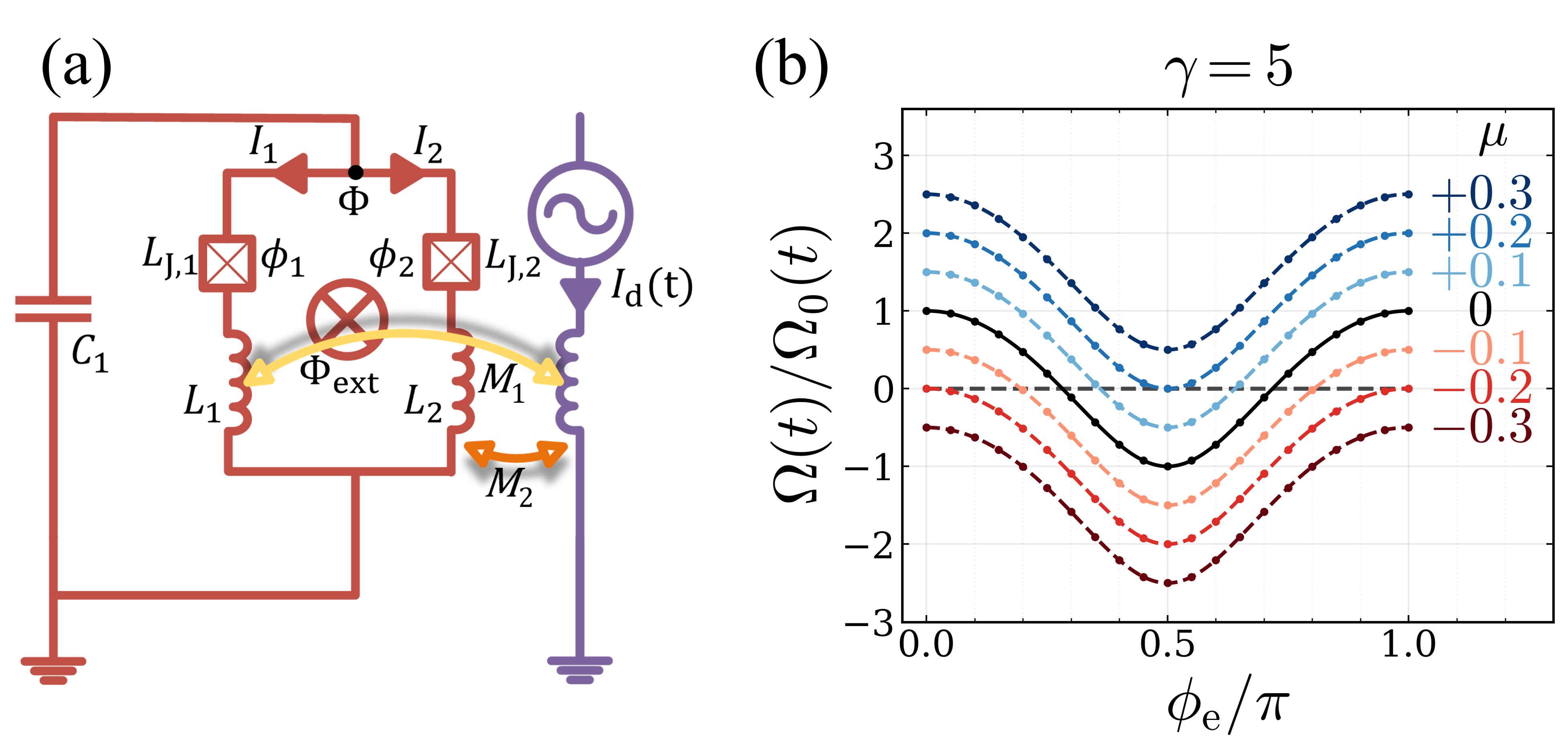}
	\caption{(a) Equivalent circuit of the XYZ line coupled to the SQUID loop of a transmon qubit. Here $L_{\mathrm{J},i}$ ($i=1,2$) is the Josephson inductance, $C_{i}$ is the shunt capacitance of the qubit, $L_{1}$ and $L_{2}$ are the branch trace inductances, $\Phi$ is the node flux of the loop, $I_{\mathrm{d}}(t)$ is the RF driving current, and $M_1$ and $M_2$ are the mutual inductances between the XYZ line and the two branches. (b) Relative XYZ line driving coupling strength $\Omega(t)/\Omega_0(t)$ versus the external flux $\phi_{\mathrm{e}}/\pi$, for $\gamma=5$ and $\mu$ ranging from $-0.3$ to $0.3$. The ratio depends only on $\gamma$, $\mu$, and $\phi_{\mathrm{e}}$.}
\label{fig:fig4}
\end{figure}

In this section, we consider a simplified circuit of the XYZ line driving model, shown in FIG.~\ref{fig:fig4}(a). $L_{\mathrm{J},1}$ and $L_{\mathrm{J},2}$ are the Josephson inductances of the two junctions, $L_1$ and $L_2$ are the trace inductances of the two branches, $\phi_1$ and $\phi_2$ are the Josephson phases across the two junctions, $\Phi$ is the node flux of the SQUID loop, and $\Phi_{\mathrm{ext}}$ is the external flux threading the loop. The currents in the two branches are $I_1$ and $I_2$, and the XYZ line carries a RF current $I_{\mathrm{d}}(t)$ at the qubit frequency. In this model, the XYZ line (purple) is inductively coupled to the two branches of the SQUID loop of the transmon qubit (red) with mutual inductances $M_1$ and $M_2$. 

Within the harmonic approximation, the effective inductance and mutual inductance of the qubit take the same forms as in Eqs.~(\ref{eqL}) and (\ref{eqM}):
\begin{align}
\begin{split} L_{\mathrm{eff}}&=\frac{(L_{\mathrm{J},1}+L_1)(L_{\mathrm{J},2}+L_2)}{(L_{\mathrm{J},1}+L_{\mathrm{J},2}+L_1+L_2)} \\
M_{\mathrm{eff}}&=\frac{M_1(L_{\mathrm{J},2}+L_2)+M_2(L_{\mathrm{J},1}+L_1)}{(L_{\mathrm{J},1}+L_{\mathrm{J},2}+L_1+L_2)}
\end{split}
\end{align}
where $L_{\mathrm{J},i}=L_{\mathrm{J},i}^{\min}/\cos\phi_{i}$, $L_{\mathrm{J},i}^{\min}=\hbar/(2eI_{\mathrm{c},i})$, with $I_{\mathrm{c},i}$ being the critical current of the $i$th Josephson junction. In practice, the Josephson inductance $L_{\mathrm{J},i}$ is typically much larger than the trace inductance $L_{i}$, so we neglect the trace inductance in the following derivation. This yields $L_{\mathrm{eff}}=\frac{L_{\mathrm{J},1}L_{\mathrm{J},2}}{(L_{\mathrm{J},1}+L_{\mathrm{J},2})}$, and $M_{\mathrm{eff}}=\frac{M_1L_{\mathrm{J},2}+M_2L_{\mathrm{J},1}}{(L_{\mathrm{J},1}+L_{\mathrm{J},2})}$. Analogous to our earlier discussion, the relative weights of the two numerator terms can be tuned such that $M_{\mathrm{eff}}=0$ under suitable external flux $\Phi_{\mathrm{ext}}$. The Hamiltonian of the mutual inductance driving model can be written as:
\begin{equation}
	H_{\mathrm{d}}(t) = \frac{M_{\mathrm{eff}}}{L_{\mathrm{eff}}}\cdot I_{\mathrm{d}}(t)\cdot \hat{\Phi},
\end{equation}
where $\hat{\Phi} = \Phi_{\mathrm{zpf}}(\hat{a}^{\dagger}+\hat{a}),\ \Phi_{\mathrm{zpf}} = \frac{\Phi_{0}}{2\pi}\phi_{\mathrm{zpf}}$ is the zero-point phase fluctuation of the qubit. Under suitable design parameters, tuning the external flux of the qubit (i.e., tuning the qubit frequency) enables the effective drive coupling to be switched off.

We also rigorously derive the expression for the effective XYZ line coupling strength. Here, we define the mutual inductance ratio \(\mu=M_{2}/M_{1}\) and the asymmetry of the SQUID \(\gamma=I_{\mathrm{c},2}/I_{\mathrm{c},1}\). By utilizing the superconducting phase relationship within the SQUID loop, we get:
\begin{align}
	\begin{split}
	H_{\mathrm{d}}(t) &= \overbrace{M_1 I_{\mathrm{c},1} I_{\mathrm{d}}(t)}^{\Omega_0(t)}\\
	         &\quad\cdot \sqrt{(1+\mu\gamma)^2\cos^{2}\phi_{\mathrm{e}}+(1-\mu\gamma)^2\sin^{2}\phi_{\mathrm{e}}}\\
	         &\quad\cdot \cos(\phi_0-\phi_{\mathrm{M}})\,\sin\hat{\theta}\\
	&\overset{\sin\hat\theta\,\simeq\,\hat\theta}{\scalebox{2.4}[1]{$\approx$}}\;\Omega(t)\,\hat{\theta}
	\end{split}
	\label{eq3}
\end{align}
where $\tan{\phi_0}=d\tan{\phi_{\mathrm{e}}}$, $\tan{\phi_{\mathrm{M}}=d_{\mathrm{M}}\cdot \tan{\phi_{\mathrm{e}}}}$, $d=(\gamma-1)/(\gamma+1)$, $d_{\mathrm{M}}=(\gamma\mu-1)/(\gamma\mu+1)$ and $\hat{\theta}$ is the reduced node flux of the qubit relative to its equilibrium point, fluctuating around 0 ($\hat{\theta}\simeq0$)~\cite{Yanreview}. A complete derivation is provided in the Supplemental Material.

For $\gamma = 5$, the relative magnitudes of the effective coupling strength $\Omega(t)/\Omega_0(t)$ as a function of $\phi_{\mathrm{e}}$ is plotted for several values of \(\mu\) in FIG.~\ref{fig:fig4}(b). A decoupling point exists only when $|\gamma\mu|\leq1$, where the interference factor $\cos(\phi_0-\phi_{\mathrm{M}})$ vanishes at the flux bias
$\phi_{\mathrm{e}}^*=\arctan\sqrt{-1/(d\,d_{\mathrm{M}})}$, thereby turning off the drive. For $|\gamma\mu|>1$ the drive remains non-zero over the entire flux period.

\section{\label{sec:level4} CONCLUSIONS}
In summary, we proposed a control-free coupler scheme tuned solely by the
qubit frequency, with no control line for the coupler. At the decoupling point, the XY coupling and the residual ZZ interaction vanish
simultaneously, and a simulated CZ gate exceeds $99.99\%$ fidelity within
47.5~ns in the absence of decoherence. The same principle also yields a qubit-frequency-tuned XYZ line driving model. 

To strengthen the coupling while keeping the trace inductances small, the coupler can be replaced by an RF-SQUID, forming a gmon-like structure with $L_{\mathrm{c}}=L_3+L_4+L_{\mathrm{Jc}}$. Unlike the gmon, its bias is fixed after calibration, the coupling is switched by the qubit frequency, and the Josephson inductance of RF-SQUID is tuned to cancel the total coupler inductance, pushing its frequency far from the qubits and suppressing leakage. We believe our work offers a practical route toward scalable superconducting processors.

\section{ACKNOWLEDGMENTS}
\begin{acknowledgments}
We thank Wen Zheng, Jianwen Xu and Zhuang Ma for valuable
discussions. This work is supported by National Natural Science Foundation of China under
Grants No. 12674602, 92365206, 92565301.

\end{acknowledgments}

\section{DATA AVAILABILITY}
The data and code that support the findings of this article are available from the corresponding authors upon reasonable request.

\providecommand{\noopsort}[1]{}\providecommand{\singleletter}[1]{#1}%

\makeatletter\global\let\@FMN@list\@empty\makeatother
\clearpage
\onecolumngrid

\begin{center}
{\Large\bfseries Supplemental Material for ``Tunable Coupling Scheme with Control-Free Coupler for Two-Qubit Gates''}\\[6pt]
Luojia Xu, Haifeng Yu, and Xuegang Li
\end{center}

\noindent This Supplemental Material provides the detailed derivations and simulation parameters supporting the main text.
\appendix
\makeatletter\c@secnumdepth=3\makeatother
\setcounter{equation}{0}
\setcounter{figure}{0}
\setcounter{table}{0}
\makeatletter\@removefromreset{equation}{section}\makeatother
\renewcommand{\thefigure}{S\arabic{figure}}
\renewcommand{\thetable}{S\arabic{table}}
\renewcommand{\theequation}{S\arabic{equation}}
\renewcommand{\theHfigure}{S\arabic{figure}}
\renewcommand{\theHtable}{S\arabic{table}}


\section{\label{Q-XYZcircuit}XYZ line mutual inductance coupling with qubit}

We derive the result of mutual inductance coupling between XYZ line and qubit, shown in FIG.~4 of the main text. The complete Hamiltonian of the system can be written as:

\begin{align}
    &H(t) = H_{\mathrm{Q}} + H_{\mathrm{d}}(t) ,
\end{align}
where $H_{\mathrm{Q}}$ is the Hamiltonian of the single qubit \cite{SM-Oliverharmonics,SM-Popharmonics}, and $H_{\mathrm{d}}(t)$ is the interaction Hamiltonian of mutual inductance coupling. In our system, the typical trace inductance of the SQUID is about 20~pH, while the Josephson inductance is larger than 10~nH. It is therefore reasonable to neglect the trace-inductance terms in $H_{\mathrm{Q}}$.

For a transmon with asymmetric Josephson junctions, the qubit Hamiltonian can be written as:
\begin{align}
\begin{split}
    H_{\mathrm{Q}} = 4E_{\mathrm{C}} \hat{n}^2 
    - \underbrace{(E_{\mathrm{J},1} + E_{\mathrm{J},2}) \sqrt{\cos^2 \phi_{\mathrm{e}} + d^2 \sin^2 \phi_{\mathrm{e}}}}_{E_{\mathrm{J}}(\phi_{\mathrm{e}})} \cdot \cos{\underbrace{(\hat{\phi}-\phi_{0})}_{\hat{\theta}}}
\end{split},
\end{align}
where $E_{\mathrm{C}}$ is the charging energy, $\hat{n}$ is the Cooper-pair number operator on the island, and $E_{\mathrm{J},i}$ $(i=1,2)$ is the Josephson energy of junction $i$. Here, $\phi_{\mathrm{e}}$ denotes half of the reduced external flux, and $\hat{\phi}$ is defined as $\hat{\phi}=\hat{\phi}_{1}-\phi_{\mathrm{e}}=\hat{\phi}_{2}+\phi_{\mathrm{e}}+2n\pi,\ n \in \mathbb{Z}$, where $\hat{\phi}_{i}$ is the phase difference of the junction $i$. $\gamma=E_{\mathrm{J},2}/E_{\mathrm{J},1}$ is the ratio of the Josephson energies, with $d=(\gamma-1)/(\gamma+1)$ the junction asymmetry, and the phase offset $\phi_{0}$ is given by $\tan\phi_{0}=d\tan\phi_{\mathrm{e}}$. $E_{\mathrm{J}}(\phi_{\mathrm{e}})$ is the effective Josephson energy, and $\hat{\theta}=\hat{\phi}-\phi_{0}$ is the phase operator of the qubit relative to its equilibrium point, so that $\hat{\theta}=0$ at equilibrium. According to the Josephson relation and mutual inductance coupling, the driving Hamiltonian can be written as:
\begin{equation}
\begin{cases}
        H_{\mathrm{d}}(t) &= M_{1}I_{1}I_{\mathrm{d}}(t) + M_{2}I_{2}I_{\mathrm{d}}(t) \\
        I_{i} &= I_{\mathrm{c},i} \sin(\hat{\phi}_{i}) \\ 
        \gamma &=\frac{E_{\mathrm{J},2}}{E_{\mathrm{J},1}}=\frac{I_{\mathrm{c},2}}{I_{\mathrm{c},1}}
\end{cases} \ \  i=1,2
    \label{A1},
\end{equation}
where $M_{i}$ is the mutual inductance, $I_{\mathrm{d}}(t)$ is the driving current, $I_{i}$ is the tunneling supercurrent, and $I_{\mathrm{c},i}$ $(i=1,2)$ is the critical current of Josephson junction $i$. Defining the mutual inductance ratio $\mu=M_2/M_1$, we further express $H_{\mathrm{d}}(t)$ as:
\begin{align}
	H_{\mathrm{d}}(t) &= M_{1}I_{\mathrm{c},1}I_{\mathrm{d}}(t)\cdot(\sin{\hat{\phi}_{1}}+\mu \gamma \sin{\hat{\phi}_{2}})\\
    &= M_1 I_{\mathrm{c},1} I_{\mathrm{d}}(t) \cdot [\sin(\hat{\phi} + \phi_{\mathrm{e}}) + \mu\gamma \sin(\hat{\phi} - \phi_{\mathrm{e}})] \\
    &= M_1 I_{\mathrm{c},1} I_{\mathrm{d}}(t) \cdot [(1 + \mu\gamma) \sin\hat{\phi} \cos\phi_{\mathrm{e}} 
    + (1 - \mu\gamma) \cos\hat{\phi} \sin\phi_{\mathrm{e}}]\\
    &= M_1 I_{\mathrm{c},1} I_{\mathrm{d}}(t)
    	\cdot \sqrt{(1+\mu\gamma)^2\cos^{2}{\phi_{\mathrm{e}}}+(1-\mu\gamma)^2\sin^{2}{\phi_{\mathrm{e}}}}
	         \cdot \sin{(\underbrace{\hat{\phi}-\phi_{\mathrm{M}})}_{\hat{\theta}+\phi_{0}-\phi_{\mathrm{M}}}}
	\label{A2},
\end{align}
where $\phi_{\mathrm{M}}$ is given by $\tan\phi_{\mathrm{M}}=d_{\mathrm{M}}\cdot\tan\phi_{\mathrm{e}}$, with $d_{\mathrm{M}}=(\mu\gamma-1)/(\mu\gamma+1)$. This expression is valid for $\mu\gamma\neq-1$; at $\mu\gamma=-1$ the denominator vanishes and the relation is understood in the limiting sense, giving $\phi_{\mathrm{M}}=\pi/2\pmod{\pi}$. Noting that the reduced node flux of the qubit (generalized coordinates) is selected as $\hat{\theta} = \hat{\phi} - \phi_{0}$, we switch to this qubit-phase representation:
\begin{align}
	\begin{split}
		\sin(\hat{\phi}-\phi_{\mathrm{M}})
		&=\sin(\hat{\theta}+\phi_{0}-\phi_{\mathrm{M}})
		=\underbrace{\sin(\phi_{0}-\phi_{\mathrm{M}})\cos\hat{\theta}}_{\substack{\text{longitudinal component}}}
		\quad +\quad
		\underbrace{\cos(\phi_{0}-\phi_{\mathrm{M}})\sin\hat{\theta}}_{\substack{\text{transverse component} \\ \sin\hat{\theta}\simeq\hat{\theta}}}.
	\end{split}
\label{A222}
\end{align}
Finally, we can get the full Hamiltonian as follows:
\begin{equation}
    \begin{cases}
        H_{\mathrm{Q}} &= 4E_{\mathrm{C}} \hat{n}^2 
        - [{E_{\mathrm{J}}(\phi_{\mathrm{e}})}-\Omega(t)\tan(\phi_{0}-\phi_{\mathrm{M}})] \cdot \cos{{\hat{\theta}}}\\
    
        H_{\mathrm{d}}(t) &= \Omega(t)\cdot \sin{{\hat{\theta}}}
    \end{cases},
\end{equation}
where $\Omega_0(t)=M_1 I_{\mathrm{c},1} I_{\mathrm{d}}(t)$ and $\Omega(t)=\Omega_0(t)\sqrt{(1+\mu\gamma)^2\cos^{2}{\phi_{\mathrm{e}}}+(1-\mu\gamma)^2\sin^{2}{\phi_{\mathrm{e}}}}\,\cos(\phi_0-\phi_{\mathrm{M}})$ is the drive amplitude in Eq.~(12) of the main text. The two drive-dependent terms in Eq.~\eqref{A222} are the longitudinal and transverse quadratures of the same external drive: the term proportional to $\sin(\phi_{0}-\phi_{\mathrm{M}})\cos\hat{\theta}$ modulates the potential energy and hence the qubit frequency, whereas
$\cos(\phi_{0}-\phi_{\mathrm{M}})\sin\hat{\theta}$
is the drive term. Expanding  $\sin\hat{\theta}$  about $\theta=0$ gives
$\sin\hat{\theta}=\hat{\theta}-\hat{\theta}^{3}/6+\cdots\simeq\theta_{\mathrm{zpf}}(\hat{a}+\hat{a}^{\dagger})$,
where the first-order linear term provides the resonant single-photon drive, with $\theta_{\mathrm{zpf}}=[2E_{\mathrm{C}}/E_{\mathrm{J}}(\phi_{\mathrm{e}})]^{1/4}$ the zero-point fluctuation of $\hat{\theta}$.

For the single XYZ control line circuit of Ref.~\cite{SM-EP3966751,SM-hu2026resonantsinglequbitgatestransverse}, according to our XYZ line model, the line is inductively coupled to the two branches of the SQUID with equal magnitude and opposite sign, i.e., $M_2\simeq-M_1$ ($\mu\simeq-1$) in our notation. A symmetric SQUID has $\gamma=1$ and $\phi_0=0$. Then the coefficient $1+\mu\gamma$ of the $\sin\hat{\phi}$ term in Eq.~(S6) vanishes, leaving only the longitudinal $\cos\hat{\phi}$ term. Thus, a symmetric double-junction SQUID cannot be driven by a mutual-inductance line is reproduced by our general result as the $\mu\gamma=-1$ case. For $\gamma\ne1$ the coefficient $1+\mu\gamma$ is nonzero and the transverse drive is restored, consistent with the asymmetry requirement of that work. More generally, the cancellation condition is $\mu\gamma=-1$: for a symmetric-junction SQUID ($\gamma=1$) with $\mu\ne-1$, the coefficient $1+\mu\gamma=1+\mu$ is also nonzero, so the transverse drive remains nonzero even in the absence of junction asymmetry. The transverse drive vanishes only when $\mu=-1$ in that case.

\section{\label{Q-Qcircuit}The mutual inductance coupling model of two qubits in the harmonic approximation}

\begin{figure}[htbp]
	\includegraphics[width=0.9\textwidth]{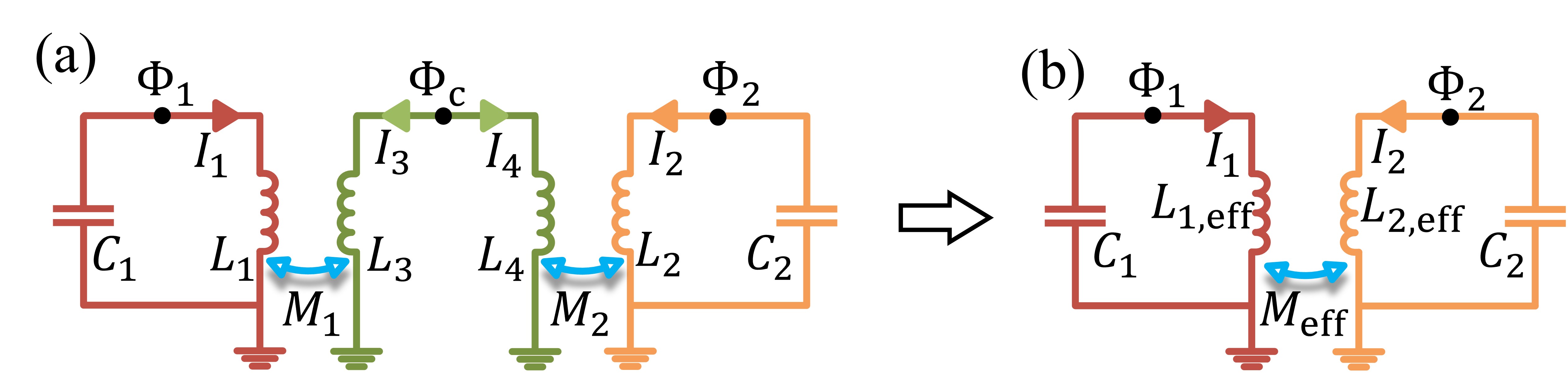}
	\caption{An equivalent circuit diagram of qubit-qubit coupling model in the harmonic approximation. (a) Same as in FIG.~2(b) of the main text. (b) $L_{i,\mathrm{eff}}$ ($i=1,2$) and $M_{\mathrm{eff}}$ are the effective inductance of the equivalent part corresponding to qubit $i$ and the effective mutual inductance between the equivalent parts corresponding to qubit $i$ and the coupler. The direction of the current in the circuit is as shown in the figure.}
	\label{fig:fig5}
\end{figure}

The qubit-qubit coupling circuit in the harmonic approximation discussed in Sec.~II of the main text is shown in FIG.~\ref{fig:fig5}(a). Here, we only consider the two qubits model by eliminating the coupler, as illustrated in FIG.~\ref{fig:fig5}(b). The flux-current relationship is:
\begin{equation}
\left(
\begin{array}{l}
\Phi_{1} \\
\Phi_{2} 
\end{array}
\right)
=\mathcal{L}
\left(
\begin{array}{l}
I_{1} \\
I_{2} 
\end{array}
\right),\ \ 
\mathcal{L}=
\left(
\begin{array}{ll}
L_{1,\mathrm{eff}} & M_{\mathrm{eff}} \\
M_{\mathrm{eff}} & L_{2,\mathrm{eff}}
\end{array}
\right),
\end{equation}
where the effective inductances and the effective mutual inductances are:

\begin{equation} \label{eqMeffS}
\begin{cases}
L_{1,\mathrm{eff}}=L_{1}-\dfrac{M_{1}^{2}}{L_{\mathrm{c}}},\\[10pt]
L_{2,\mathrm{eff}}=L_{2}-\dfrac{M_{2}^{2}}{L_{\mathrm{c}}},\\[10pt]
M_{\mathrm{eff}}=\dfrac{M_{1}M_{2}}{L_{\mathrm{c}}},
\end{cases}
\end{equation} 
where $L_{\mathrm{c}}=L_{3}+L_{4}$ is the total inductance of the coupler.
We can get the current-flux relationship by inverting the inductance matrix $\mathcal{L}^{-1}$:
\begin{equation}
\left\{
\begin{aligned}
I_{1} &= (L_{2,\mathrm{eff}}\Phi_{1}-M_{\mathrm{eff}}\Phi_{2})/\Delta \\
I_{2} &= (L_{1,\mathrm{eff}}\Phi_{2}-M_{\mathrm{eff}}\Phi_{1})/\Delta
\end{aligned}
\right. , \ \ \Delta=L_{1,\mathrm{eff}}L_{2,\mathrm{eff}}-M_{\mathrm{eff}}^{2}
\label{A12}
\end{equation}
The kinetic energy term and potential energy term of the system are written as:
\begin{equation}
\begin{split}
T &= \frac{1}{2}C_{1}\dot{\Phi}_{1}^{2}+\frac{1}{2}C_{2}\dot{\Phi}_{2}^{2}\\
U &= \frac{1}{2}L_{1,\mathrm{eff}}I_{1}^{2}+\frac{1}{2}L_{2,\mathrm{eff}}I_{2}^{2}+M_{\mathrm{eff}}I_{1}I_{2}
\end{split}
\label{A11}
\end{equation}
Bringing Eq.~(\ref{A12}) into Eq.~(\ref{A11}), we further obtain the Lagrangian of the system:
\begin{equation}
\begin{split}
	L&=T-U\\
	&=\sum_{i=1,2}{\frac{1}{2}C_{i}\dot{\Phi}_{i}^{2}}-\frac{1}{2\Delta}(L_{2,\mathrm{eff}}\Phi_{1}^{2}+L_{1,\mathrm{eff}}\Phi_{2}^{2}-2M_{\mathrm{eff}}\Phi_{1}\Phi_{2})
\end{split}
\label{A13}
\end{equation}
In order to verify the correctness of Eq.~(\ref{A13}), we use the Euler-Lagrange equation:
\begin{equation}
\begin{split}
	&\frac{d}{dt}\left(\frac{\partial L}{\partial \dot{\Phi}_{i}}\right) - \frac{\partial L}{\partial \Phi_{i}} = 0, \quad i=1,2 \\[4pt]
	\Rightarrow \; & \ddot{\Phi}_{i} + \frac{L_{j,\mathrm{eff}}\,\Phi_{i} - M_{\mathrm{eff}}\,\Phi_{j}}{C_{i}\,\Delta} = 0
\end{split}
\end{equation}
which is consistent with the result from Kirchhoff's voltage law:
\begin{equation}
\left\{
\begin{aligned}
\dot{\Phi}_{i} &= \frac{Q_{i}}{C_{i}} \\
I_{i} &= -\frac{dQ_{i}}{dt}
\end{aligned}
\right. \Rightarrow \ddot{\Phi}_{i} + \frac{L_{j,\mathrm{eff}}\,\Phi_{i} - M_{\mathrm{eff}}\,\Phi_{j}}{C_{i}\,\Delta} = 0
\end{equation}
The negative sign in the second line of the equation set is because of the definition of the direction of current and voltage. For capacitor, by default, the current flows into the positive plate and out of the negative plate.

The generalized coordinates and the generalized momenta of the system are $\Phi_{i}$ and $P_{i}=\partial L/\partial \dot{\Phi}_{i} = C_{i} \dot{\Phi}_{i} = Q_{i},(i=1,2)$. Then the Hamiltonian can be written as:
\begin{equation}
\begin{split}
    H &= \sum_{i} P_{i}\dot{\Phi}_{i} - L \\
    &= \sum_{\substack{i,j=1,2}}^{ i \neq j} 
       \underbrace{\left(\frac{1}{2}C_{i}\dot{\Phi}_{i}^{2}+\frac{L_{j,\mathrm{eff}}}{2\Delta}\Phi_{i}^{2}\right)}_{H_{i,\mathrm{eff}}}
       \;-\; \underbrace{\frac{M_{\mathrm{eff}}}{\Delta}\Phi_{1}\Phi_{2}}_{H_{\mathrm{c}}}
\end{split}
\label{A14}
\end{equation}
Here $H_{i,\mathrm{eff}}$ is the effective Hamiltonian of the equivalent LC circuit of the $i$th qubit and $H_{\mathrm c}$ is the coupling term.

\begin{figure}[!t]
	\includegraphics[width=0.75\textwidth]{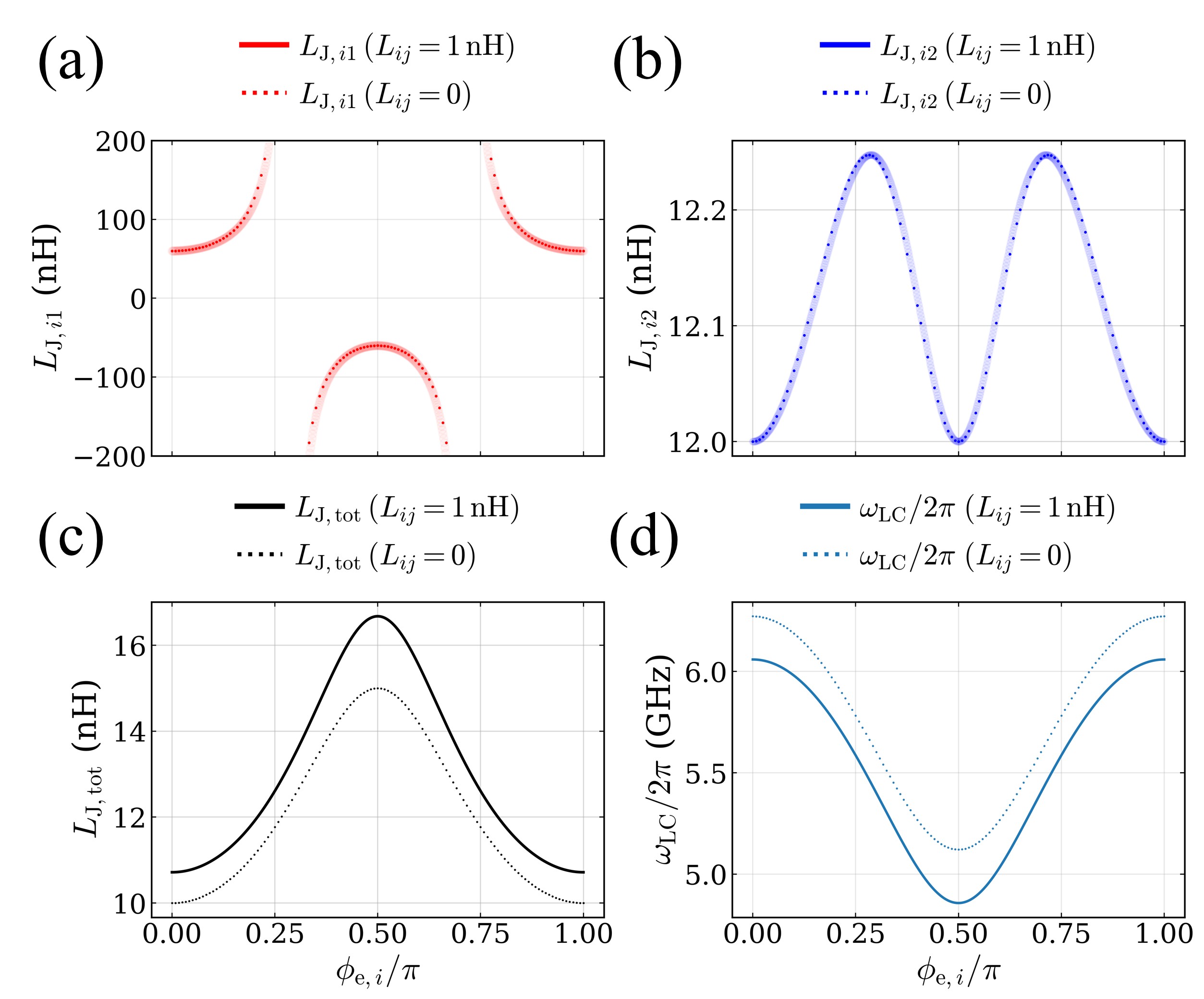}
	\caption{Comparison diagram for the results with trace inductance $L_{ij}=0$ (dotted) and $L_{ij}=1$ nH (solid) $(i,j=1,2)$. (a)(b) The results of Josephson inductances corresponding to the two Josephson junctions. (c)(d) The total effective inductance of the SQUID loop and the corresponding effective frequency $\omega_{\mathrm{LC}}/2\pi$ in the harmonic approximation, respectively.}
	\label{fig:fig6}
\end{figure}

We second quantize the Hamiltonian by defining:
\begin{equation}
\begin{cases}
\Phi_{i}=\Phi_{\mathrm{zpf},i}(\hat{a}_{i}^{\dagger}+\hat{a}_{i}),\\
\Phi_{\mathrm{zpf},i}=\sqrt{\frac{\hbar L_{i,\mathrm{eff}}^{'}\omega_{i}}{2}},\\  \omega_{i}=\sqrt{\frac{1}{L_{i,\mathrm{eff}}^{'}C_{i}}}, 
\end{cases}
\end{equation}
where $L_{i,\mathrm{eff}}^{'}=\Delta/L_{j,\mathrm{eff}}$, and $\hat{a}_{i}$ and $\hat{a}_{i}^\dagger$ ($i=1,2$) are the annihilation and
creation operators. Finally, the full Hamiltonian is given by:
\begin{equation}
\begin{split}
	H = \sum_{i=1,2}{\hbar\omega_{i}(\hat{a}_{i}^{\dagger}\hat{a}_{i}+\frac{1}{2})} \underbrace{-\frac{M_{\mathrm{eff}}}{\Delta}\Phi_{\mathrm{zpf},1}\Phi_{\mathrm{zpf},2}}_{\hbar g}(\hat{a}_{1}^{\dagger}+\hat{a}_{1})(\hat{a}_{2}^{\dagger}+\hat{a}_{2}).
\end{split}\label{H_tq}
\end{equation}

\section{\label{SQUID_phase}Superconducting quantum phase assignment in the SQUID loop}

In this section, we give the superconducting phase distribution relationship within the SQUID loop shown in FIG.~2(c) of the main text.
The fluxoid quantization condition gives:
\begin{equation}
\begin{aligned}
\overbrace{\Big(\phi_{i1}+\phi_{\mathrm{L},i1}\Big)}^{\varphi_{i1}}
-\overbrace{\Big(\phi_{i2}+\phi_{\mathrm{L},i2}\Big)}^{\varphi_{i2}} =2n\pi+2\phi_{\mathrm{e},i} \qquad n\in \mathbb{Z}
\end{aligned}
\label{B11}
\end{equation}
where $\varphi_{ij}$ is the node flux of the SQUID branch $j$ of qubit $i$, and the reduced flux of trace inductance is given by $\phi_{\mathrm{L},ij} = 2\pi L_{ij}I_{\mathrm{c},ij}\sin\phi_{ij}/\Phi_{0}, (i,j=1,2)$. Then, using the definition $L_{\mathrm{J},ij}^{\min}\equiv \hbar/(2eI_{\mathrm{c},ij})=\Phi_{0}/(2\pi I_{\mathrm{c},ij})$ and the zero-current condition at the equilibrium point, we obtain the equation set:
\begin{equation}
\left\{
\begin{aligned}
&\overbrace{\Big(\phi_{i1}+\frac{L_{i1}}{L_{\mathrm{J},i1}^{\min}}\sin\phi_{i1}\Big)}^{\varphi_{i1}}
-\overbrace{\Big(\phi_{i2}+\frac{L_{i2}}{L_{\mathrm{J},i2}^{\min}}\sin\phi_{i2}\Big)}^{\varphi_{i2}} =2n\pi+2\phi_{\mathrm{e},i} \qquad n\in \mathbb{Z}\\
&I_{\mathrm{c},i1}\sin\phi_{i1}+I_{\mathrm{c},i2}\sin\phi_{i2}=0
\end{aligned}
\right.
\label{B1}
\end{equation}
Substituting the lower equation of Eq.~(\ref{B1}) into the upper one and using $\gamma=I_{\mathrm{c},i2}/I_{\mathrm{c},i1}=L_{\mathrm{J},i1}^{\mathrm{min}}/L_{\mathrm{J},i2}^{\mathrm{min}}$, we obtain:
\begin{equation}
\left\{
\begin{aligned}
	&\phi_{i1}-\arcsin\!\left(-\frac{1}{\gamma}\sin\phi_{i1}\right) + \frac{L_{i1}+L_{i2}}{L_{\mathrm{J},i1}^{\mathrm{min}}}\sin{\phi_{i1}} = 2\phi_{\mathrm{e},i}+2n\pi \\
	&\phi_{i2}=\arcsin\!\left(-\frac{1}{\gamma}\sin\phi_{i1}\right)
\end{aligned}
\right.
\label{B2}
\end{equation}
By numerically solving Eqs.~(\ref{B2}), we obtain the superconducting phases of the Josephson junctions for a given reduced external flux $\phi_{\mathrm{e},i}$, as shown in FIG.~2(d) of the main text. Taking $L_{\mathrm{J},i1}^{\min}=60$~nH, $L_{\mathrm{J},i2}^{\min}=12$~nH, $\gamma_i=5$, and $E_{\mathrm{C},i}/h=300$~MHz $(i=1,2)$, we illustrate the influence of the trace inductances $L_{ij}$ on the Josephson
inductances $L_{\mathrm{J},i1}$ and $L_{\mathrm{J},i2}$, with and without $L_{ij}$ in FIG.~\ref{fig:fig6}(a) and (b). The total inductance of the SQUID is shown in FIG.~\ref{fig:fig6}(c), and the corresponding qubit frequency $\omega_{\mathrm{LC}}$ in the harmonic approximation is plotted in FIG.~\ref{fig:fig6}(d).

\section{\label{NONLINEAR CIRCUIT MODEL}Derivation of nonlinear circuit}

In this section, we introduce the exact diagonalization result of the nonlinear circuit shown in FIG.~2(a) of the main text. 

\begin{figure}[htbp]
	\includegraphics[width=0.9\textwidth]{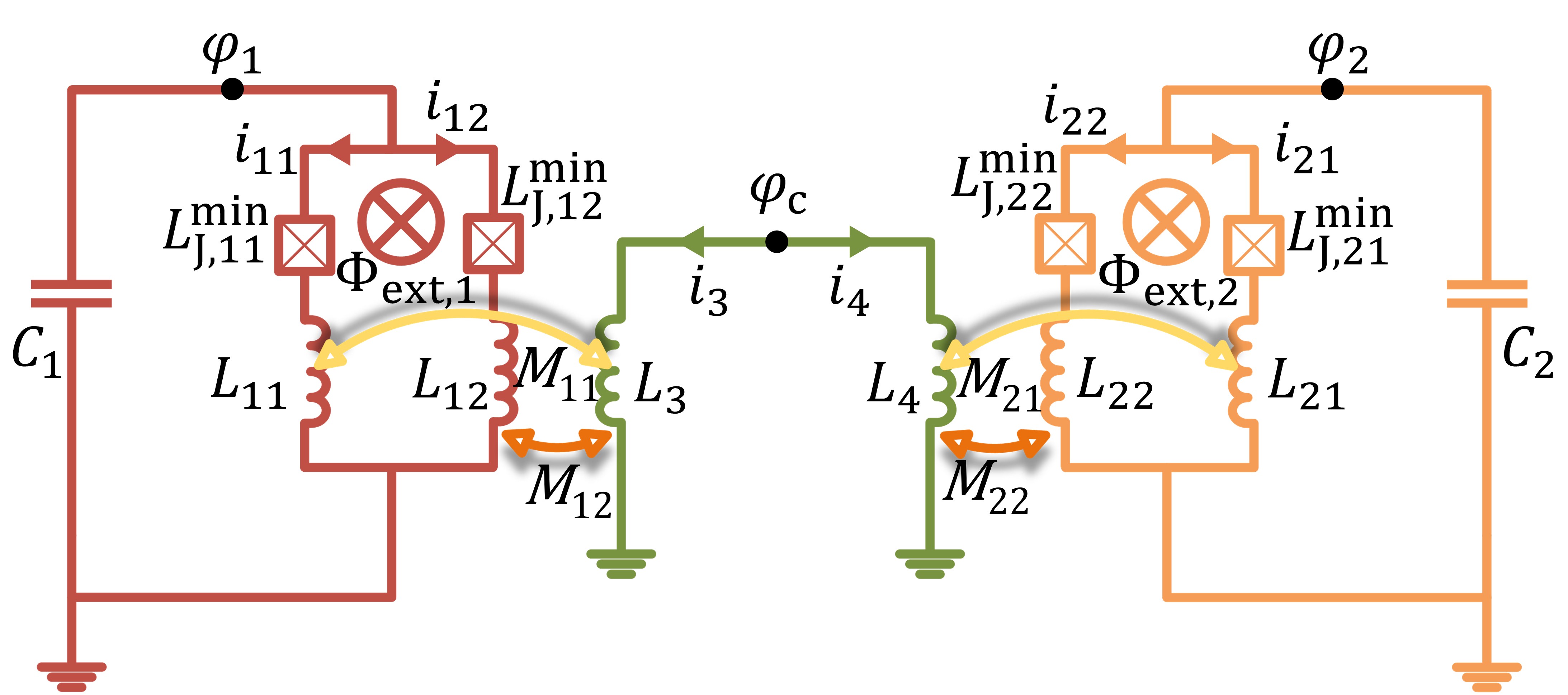}
	\caption{The circuit schematic of the control-free coupler scheme. $\varphi_i(i = 1, 2, c)$ is the node flux of qubits and the coupler. $i_{ij}$ and $L_{\mathrm{J},ij}^{\mathrm{min}}$, $(i,j=1,2)$ are the current and minimum Josephson inductance of SQUID branch $j$ of qubit $i$. $i_3$ and $i_4$ are the currents flowing through the coupler. The remaining components are the same as those in FIG.~2(a) of the main text.}
	\label{fig:fig7}
\end{figure}

\subsection{\label{exact diagonalization}Exact Diagonalization of the Control-free Coupler Scheme}

The circuit diagram of the control-free coupler scheme is shown in FIG.~\ref{fig:fig7}. The node flux variables $\varphi_1,\varphi_2$ are generalized coordinates. The complete Lagrangian for the circuit is
\begin{equation}
	L = \sum_{i=1,2} \left( \frac{\Phi_0}{2\pi} \right)^2 \frac{C_{i}}{2} \dot{\varphi}_{i}^2 - U,
\end{equation}
where the potential energy $U$ is composed of two parts: the potential energy $U_{\mathrm{J}}$ of all Josephson junctions and the magnetic field energy $U_{\mathrm{mag}}$ related to all trace inductances:
\begin{equation}
\begin{cases}
\begin{aligned}
&U = U_{\mathrm{J}} + U_{\mathrm{mag}}\\
&U_{\mathrm{J}} = \sum_{i,j} E_{\mathrm{J},ij}\,(1-\cos\phi_{ij}) , \quad \quad E_{\mathrm{J},ij}=I_{\mathrm{c},ij}\frac{\Phi_0}{2\pi} \\
&U_{\mathrm{mag}} = \frac{1}{2}L_{11}i_{11}^2 + \frac{1}{2}L_{12}i_{12}^2 
                  + \frac{1}{2}L_{21}i_{21}^2 + \frac{1}{2}L_{22}i_{22}^2 
 + \frac{1}{2}(L_{3}+L_{4})i_{\mathrm{c}}^2 \\
&\quad \quad \ + M_{11}i_{11}i_{\mathrm{c}} + M_{12}i_{12}i_{\mathrm{c}} - M_{21}i_{21}i_{\mathrm{c}} - M_{22}i_{22}i_{\mathrm{c}}
\end{aligned}\label{potential U}
\end{cases}.
\end{equation}
According to the Josephson relation and Kirchhoff's current law, we have:
\begin{subequations}\label{eq:B1}
\begin{empheq}[left=\empheqlbrace]{align}
  i_{ij}-I_{\mathrm{c},ij}\sin\phi_{ij} = 0
    \label{eq:B1(a)} \\[4pt]
  i_{3}+i_{4} = 0
    \label{eq:B1(b)}
\end{empheq}
\end{subequations}
Since the two branches of the SQUID loop are connected in parallel between the same nodes, they share the same voltage and the same reduced node flux of the qubit. Taking into account the flux contribution from mutual inductance and applying fluxoid quantization in a manner similar to Appendix \ref{SQUID_phase}, we obtain the following set of equations:
\begin{equation}
\begin{cases}
         \phi_{i1}+\frac{L_{i1}}{L_{\mathrm{J},i1}^{\mathrm{min}}}\sin{\phi_{i1}}+s_{i}\cdot\frac{2\pi}{\Phi_0}M_{i1}i_{\mathrm{c}} = \varphi_{i} + \phi_{\mathrm{e},i} \\
        \phi_{i2}+\frac{L_{i2}}{L_{\mathrm{J},i2}^{\mathrm{min}}}\sin{\phi_{i2}}+s_{i}\cdot\frac{2\pi}{\Phi_0}M_{i2}i_{\mathrm{c}} = \varphi_{i} - \phi_{\mathrm{e},i} \\
        L_3 i_{\mathrm{c}} + M_{11} i_{11} + M_{12} i_{12} = -L_4 i_{\mathrm{c}} + M_{21} i_{21} + M_{22} i_{22}
        
    \label{eq:B2}
\end{cases}
\end{equation}
where $\phi_{\mathrm{e},i}$ denotes the reduced external flux for qubit $i$, and $s_1=+1,\ s_2=-1$, with the sign determined by the current direction in the mutual-inductance coupler. Here, we define $i_{\mathrm{c}} = i_3=-i_4$.

We construct the system Hamiltonian as:
 \begin{equation}
	H =  \sum_{i=1,2} \left( \frac{2\pi}{\Phi_0} \right)^2 \frac{p_{i}^2}{2C_{i}} + U,
 \end{equation}
where $U$ is given by Eq.~\ref{potential U}, and $p_i$ is given by:
\begin{equation}
p_{i}=\displaystyle \frac{\partial L}{\partial \dot{\varphi}_{i}} = \left( \frac{\Phi_0}{2\pi} \right)^2C_{i} \dot{\varphi}_{i}.
\end{equation}
where $p_i$ and $\varphi_i$ are canonically conjugate variables,
and $p_i = -i\hbar\,\partial/\partial \varphi_i$. Here, we define the kinetic energy operator as:
\begin{equation}
	\begin{aligned}
	T_i = -\left(\frac{2\pi}{\Phi_0}\right)^2 \frac{\hbar^2}{2C_{i}}\left(\frac{\partial}{\partial\varphi_i}\right)^2
    \end{aligned}.
\end{equation}

Here, we discretize the Hamiltonian on a two-dimensional grid in the coordinates $\varphi_1$ and $\varphi_2$. The basis states are $|\varphi_1,\varphi_2\rangle$ with $\varphi_{i}=-N\Delta\phi/2+k\Delta\phi$ ($k=0,\dots,N-1$), where $\Delta\phi=2\pi/N$ (with $N=50$) is the mesh spacing. Periodic boundary conditions are imposed along both directions. For the coordinate $\varphi_1$, applying the kinetic-energy operator and using the central difference method gives:
\begin{equation}
	\begin{aligned}
	T_1 \ |\varphi_1,\varphi_2\rangle = -\left(\frac{2\pi}{\Phi_0}\right)^2\frac{\hbar^2}{2C_{1}(\Delta \phi)^2}\Big(|\varphi_1+\Delta \phi,\varphi_2\rangle  +|\varphi_1-\Delta \phi,\varphi_2\rangle  -2|\varphi_1,\varphi_2\rangle\Big)
    \end{aligned},
    \label{eq:B4}
\end{equation}
and the same procedure can be applied to $T_2$ and coordinate $\varphi_2$. At each grid point $(\varphi_1,\varphi_2)$, we use Eq.~(\ref{eq:B4}) to obtain the kinetic-energy contributions, which are the nearest-neighbor off-diagonal matrix elements. For a fixed $\phi_{\mathrm{e},i}$, Eq.~(\ref{eq:B2}) constitutes a closed system of five equations with five unknown quantities: $\phi_{11},\phi_{12},\phi_{21},\phi_{22},i_{\mathrm{c}}$. These equations are solved via the Newton–Raphson method, and the resulting solution is substituted into Eqs.~(\ref{eq:B1}) and (\ref{potential U}) to give the diagonal matrix element $\langle\varphi_1,\varphi_2|U|\varphi_1,\varphi_2\rangle=U_{\mathrm{eff}}(\varphi_1,\varphi_2)$. All Hamiltonian matrix elements are then constructed within this discrete basis.

In this work, we consider two identical qubits with the parameters listed in Table~\ref{tab:params} and scan their external fluxes synchronously, $\phi_{\mathrm{e},1}=\phi_{\mathrm{e},2}$, over the range $[0,\pi]$. Using exact diagonalization, we compute the effective coupling strength defined by $\hbar g=(E_{+}-E_{-})/2$, where $E_{\pm}$ are the energies of the two single-excitation eigenstates. We then evaluate the residual ZZ interaction as \(\hbar J_{\mathrm{zz}}=[E_{11}-(E_{+}+E_{-})+E_{00}]/4\), with $E_{00}$, $E_{11}$ corresponding to the ground and double-excitation eigenstates, respectively. The resulting quantities as a function of the reduced flux are plotted in FIG.~3(b) of the main text.

\subsection{\label{Perturbation}Perturbative Treatment of the Control-free Coupler Scheme}
\label{app:coupling}

For a fixed set of circuit parameters and flux biases, the resulting potential energy depends only on the generalized phase coordinates $\varphi_1$ and $\varphi_2$ and is denoted by $U_{\mathrm{eff}}(\varphi_1,\varphi_2)$. Its equilibrium point $\bar{\varphi}_i$ is determined by minimizing $U_{\mathrm{eff}}$,
\begin{equation}
\frac{\partial U_{\mathrm{eff}}}{\partial \varphi_i}\Big|_{\bar{\varphi}}=0,
\qquad i=1,2.
\end{equation}
Expanding $U_{\mathrm{eff}}$ around $\bar{\varphi}$ gives
\begin{equation}
\begin{aligned}
U_{\mathrm{eff}}={}&U_{\mathrm{eff}}(\bar{\varphi})
+\sum_{i}\frac{\partial U_{\mathrm{eff}}}{\partial \varphi_i}\Big|_{\bar{\varphi}}\,x_i
+\frac{1}{2}\sum_{ij}\frac{\partial^2 U_{\mathrm{eff}}}{\partial \varphi_i\partial \varphi_j}\Big|_{\bar{\varphi}}\,x_i x_j\\
&+\frac{1}{6}\sum_{ijk}\frac{\partial^3 U_{\mathrm{eff}}}{\partial \varphi_i\partial \varphi_j\partial \varphi_k}\Big|_{\bar{\varphi}}\,x_i x_j x_k\\
&+\frac{1}{24}\sum_{ijkl}\frac{\partial^4 U_{\mathrm{eff}}}{\partial \varphi_i\partial \varphi_j\partial \varphi_k\partial \varphi_l}\Big|_{\bar{\varphi}}\,x_i x_j x_k x_l+\cdots,
\end{aligned}
\end{equation}
where $\varphi_i$ is the quantum phase operator, $\bar{\varphi}_i$ is the equilibrium phase, and $x_i=\varphi_i-\bar{\varphi}_i$ is the deviation from equilibrium. All derivatives are evaluated at $\bar{\varphi}$. The first-order term vanishes by the equilibrium condition.

Truncating the expansion at second order yields the harmonic-oscillator Hamiltonian
\begin{equation}
H=\sum_{i=1,2}\left[\frac{p_i^2}{2m_i}
+\frac{1}{2}K_{ii}x_i^2\right]+K_{12}x_1x_2,
\label{eq:H_harm}
\end{equation}
where
\begin{equation}
p_i=-i\hbar\frac{\partial}{\partial \varphi_i},\qquad
m_i=\left(\frac{\Phi_0}{2\pi}\right)^2 C_i,
\qquad
K_{ij}=\frac{\partial^2 U_{\mathrm{eff}}}{\partial \varphi_i\partial \varphi_j}\Big|_{\bar{\varphi}}.
\end{equation}
The constant term $U_{\mathrm{eff}}(\bar{\varphi})$ is dropped as the energy reference. The harmonic frequency, zero-point phase fluctuation, and coupling strength are
\begin{equation}
\omega_i=\sqrt{\frac{K_{ii}}{m_i}},\qquad
\varphi_{\mathrm{zpf},i}=\sqrt{\frac{\hbar}{2m_i\omega_i}},\qquad
\hbar g^{(2)}=K_{12}\,\varphi_{\mathrm{zpf},1}\,\varphi_{\mathrm{zpf},2}.
\label{eq:g2}
\end{equation}
In the following we denote $g\equiv g^{(2)}$.

To include the leading anharmonic correction to the coupling, we retain the fourth-order terms of the expansion. The cubic terms do not contribute to the coupling matrix element between $|10\rangle$ and $|01\rangle$: for a term $\varphi_1^{p}\varphi_2^{q}$ with $p+q=3$, $p$ and $q$ cannot both be odd, whereas a nonzero matrix element between $|10\rangle$ and $|01\rangle$ requires an odd power of each coordinate. Among the quartic terms, only $\varphi_1^3\varphi_2$ and $\varphi_1\varphi_2^3$ have nonzero matrix elements between $|10\rangle$ and $|01\rangle$; the even-even terms vanish by parity. Evaluating the relevant matrix elements and using the same half-splitting convention as in Eq.~\eqref{eq:g2}, the correction to the coupling is
\begin{equation}
\delta g=\frac{1}{2}\left(
\Gamma_{1112}\,\varphi_{\mathrm{zpf},1}^3\varphi_{\mathrm{zpf},2}
+\Gamma_{1222}\,\varphi_{\mathrm{zpf},1}\varphi_{\mathrm{zpf},2}^3
\right),
\label{eq:dg}
\end{equation}
where the fourth-order Taylor coefficient is
\begin{equation}
\Gamma_{ijkl}=
\frac{\partial^4 U_{\mathrm{eff}}}
{\partial \varphi_i\partial \varphi_j\partial \varphi_k\partial \varphi_l}
\Big|_{\bar{\varphi}}.
\end{equation}
The total coupling strength is then
\begin{equation}
\tilde{g}=g+\delta g.
\label{eq:gtilde}
\end{equation}
The numerical results of coupling strengths are shown in Fig.~3(b) of the main text. The $g$ obtained from second-order perturbation agrees well with that from the harmonic approximation.

\section{\label{second_harmonic}The effect of trace inductance on the transmon}

The higher-harmonic potential terms in the qubit Hamiltonian can be induced by the trace inductances in the SQUID. For a single Josephson junction in series with its trace inductance $L$, the potential energy after eliminating the inductive phase is, to leading order in $E_{\mathrm{J}}/E_{\mathrm{L}}$~\cite{SM-Oliverharmonics},
\begin{equation}
U(\varphi)\simeq -E_{\mathrm{J}}\cos\varphi+\frac{E_{\mathrm{J}}^{2}}{4E_{\mathrm{L}}}\cos(2\varphi),
\label{singleU}
\end{equation}
where $E_{\mathrm{L}}=(\Phi_{0}/2\pi)^{2}/L$ is the inductive energy of the series inductor (for branch $i$, $E_{\mathrm{L},i}=(\Phi_0/2\pi)^2/L_i$). For the SQUID loop, the total potential energy is the sum of the two single-junction potentials,
\begin{equation}
\begin{split}
U(\varphi_{1},\varphi_{2})&=U_{1}(\varphi_{1})+U_{2}(\varphi_{2})\\
&=-E_{\mathrm{J},1}\cos\varphi_{1}+\frac{E_{\mathrm{J},1}^{2}}{4E_{\mathrm{L},1}}\cos(2\varphi_{1})
-E_{\mathrm{J},2}\cos\varphi_{2}+\frac{E_{\mathrm{J},2}^{2}}{4E_{\mathrm{L},2}}\cos(2\varphi_{2}),
\end{split}
\label{twoU}
\end{equation}
with $\varphi_{1}=\hat{\varphi}+\phi_{\mathrm{e}}$ and $\varphi_{2}=\hat{\varphi}-\phi_{\mathrm{e}}$ denoting the reduced node fluxes of SQUID branches 1 and 2, respectively. Here, for simplicity, we take the trace inductances of the two SQUID branches to be equal, $L_1=L_2=L$. Following Ref.~\cite{SM-Oliverharmonics}, the Hamiltonian of a single qubit in the phase-charge representation can be written as
\begin{equation}
\begin{split}
H_{\mathrm{Q}}={}&4E_{\mathrm{C}}\hat{n}^2
-E_{\mathrm{J}}(\phi_{\mathrm{e}})\cos{(\underbrace{\hat{\varphi}-\phi_0}_{\hat{\theta}})}
+E_{\mathrm{h}}(\phi_{\mathrm{e}})\cos{\underbrace{(2\hat{\varphi}-\phi_0')}_{2\hat{\theta}+2\phi_0-\phi_0'}},
\end{split}
\label{A16}
\end{equation}
where $E_{\mathrm{J}}(\phi_{\mathrm{e}})=E_{\mathrm{J}1}(1+\gamma)|\cos\phi_{\mathrm{e}}|\sqrt{1+d^2\tan^2\phi_{\mathrm{e}}}$ is the total Josephson energy of the SQUID loop with $d=(\gamma-1)/(\gamma+1)$; $E_{\mathrm{h}}(\phi_{\mathrm{e}})=E_{\mathrm{J}1}^2/(4E_{\mathrm{L}})(1+\gamma^2)\cos(2\phi_{\mathrm{e}})\sqrt{1+d^{\prime2}\tan^2(2\phi_{\mathrm{e}})}$ is the second-harmonic term from the trace inductance $L$, with $E_{\mathrm{L}}=(\Phi_0/2\pi)^2/L$ and $d'=(\gamma^2-1)/(\gamma^2+1)$; $\hat{\varphi}=(\varphi_1+\varphi_2)/2$ is the loop node flux; and $\tan\phi_0=d\tan\phi_{\mathrm{e}}$, $\tan\phi_0'=d'\tan2\phi_{\mathrm{e}}$. Here we shift the generalized coordinate as $\hat{\theta}=\hat{\varphi}-\phi_0$. Since the two branches are connected in parallel they share the same node voltage, and the shunt capacitance $C$ couples only to $\hat{\varphi}$. Hence $\hat{\varphi}$ is conjugate to the charge $\hat{n}$ and the kinetic energy is $4E_{\mathrm{C}}\hat{n}^2$ with $\hat{n}=-i\partial/\partial\hat{\varphi}$. The shift by $\phi_0$ is introduced because the SQUID loop is asymmetric ($\gamma\ne1$).

To obtain the oscillator operators, we expand Eq.~(\ref{A16}) around $\hat{\theta}=0$. The leading quadratic term originates from the Josephson potential, $-E_{\mathrm{J}}(\phi_{\mathrm{e}})\cos\hat{\theta}\simeq-\text{const}+\frac12E_{\mathrm{J}}(\phi_{\mathrm{e}})\hat{\theta}^2$, while the $E_{\mathrm{h}}$ term is small and modifies the curvature only weakly. Keeping the leading term, Eq.~(\ref{A16}) reduces to a harmonic oscillator, $H\simeq4E_{\mathrm{C}}\hat{n}^2+\frac12E_{\mathrm{J}}(\phi_{\mathrm{e}})\hat{\theta}^2$, with frequency $\omega=\sqrt{8E_{\mathrm{C}}E_{\mathrm{J}}(\phi_{\mathrm{e}})}$. Considering that the second-order harmonic term has a very small effect on the potential energy, the harmonic-oscillator relations derived from the LC resonator are used to construct the basis:
\begin{equation}
\left\{
\begin{aligned}
\hat{n} &= n_{\mathrm{zpf}}\cdot i(\hat{a}^{\dagger}-\hat{a}),\ \ n_{\mathrm{zpf}}=\left(\frac{E_{\mathrm{J}}(\phi_{\mathrm{e}})}{32E_{\mathrm{C}}}\right)^{1/4} \\
\hat{\theta} &= \theta_{\mathrm{zpf}}\cdot (\hat{a}+\hat{a}^{\dagger}),\ \ \theta_{\mathrm{zpf}}=\left(\frac{2E_{\mathrm{C}}}{E_{\mathrm{J}}(\phi_{\mathrm{e}})}\right)^{1/4}
\end{aligned}
\right.
\label{zpf}
\end{equation}
Substituting this basis into Eq.~(\ref{A16}) and using $\hat{\theta}=\hat{\varphi}-\phi_0$, the single-qubit Hamiltonian in the $\hat{\theta}$ representation reads
\begin{equation}
\begin{split}
H_{\mathrm{wh}}={}&4E_{\mathrm{C}}\left[n_{\mathrm{zpf}}\,i(\hat{a}^{\dagger}-\hat{a})\right]^2
-E_{\mathrm{J}}(\phi_{\mathrm{e}})\cos\!\left[\theta_{\mathrm{zpf}}(\hat{a}+\hat{a}^{\dagger})\right]\\
&+E_{\mathrm{h}}(\phi_{\mathrm{e}})\cos\!\left[2\theta_{\mathrm{zpf}}(\hat{a}+\hat{a}^{\dagger})+2\phi_0-\phi_0'\right].
\end{split}
\label{H_sec}
\end{equation}
Here the subscript ``wh'' in $H_{\mathrm{wh}}$ denotes the single-qubit Hamiltonian with the second-harmonic term included (``with harmonics'').

\begin{figure}[htbp]
	\includegraphics[width=\textwidth]{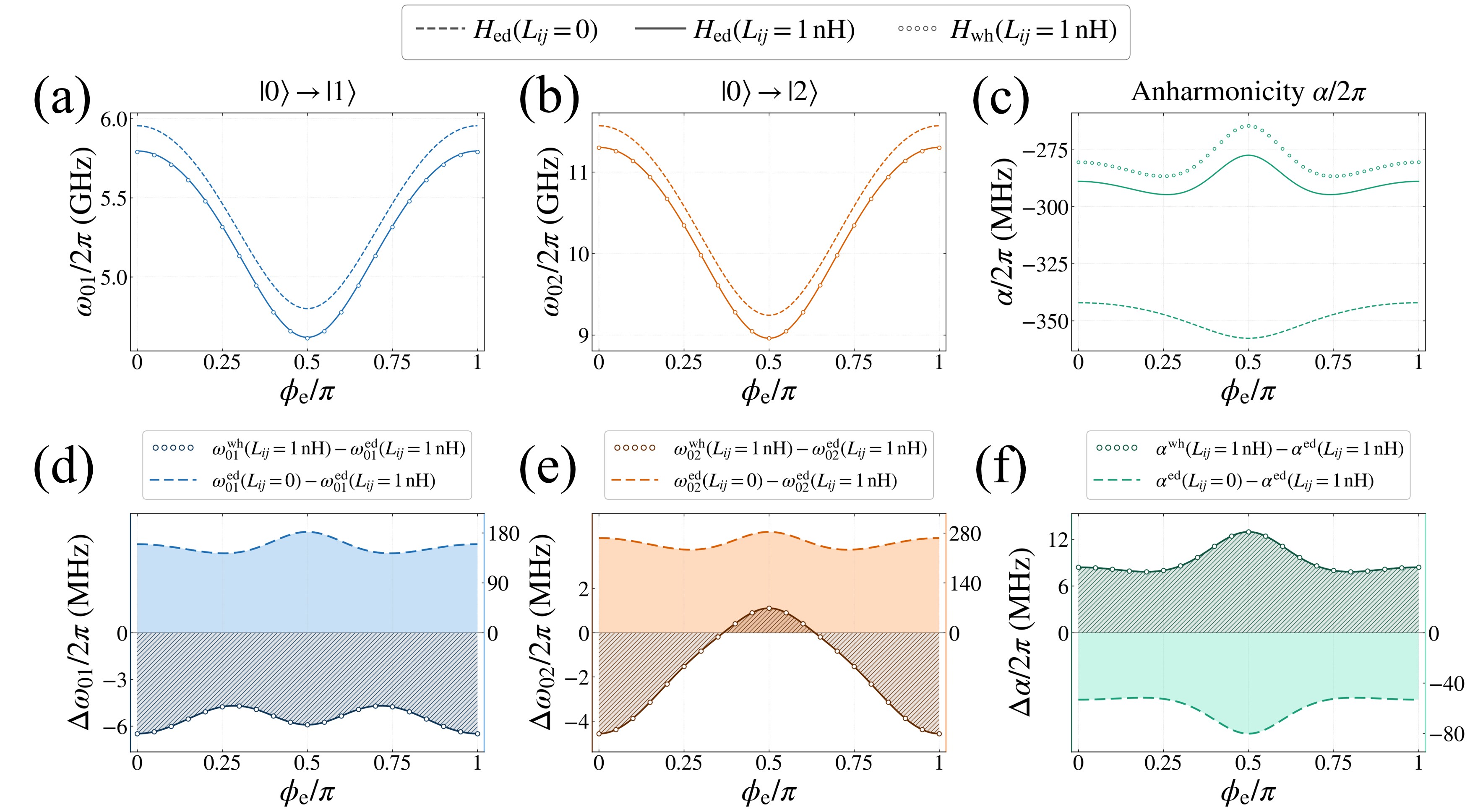}
	\caption{Comparison of the transmon spectrum obtained by exact diagonalization of the Hamiltonian in generalized coordinates ($H_{\mathrm{ed}}$) and from the second-quantized Hamiltonian ($H_{\mathrm{wh}}$). (a)--(c) Transition frequencies $\omega_{01}/2\pi$, $\omega_{02}/2\pi$, and anharmonicity $\alpha/2\pi$ versus the reduced external flux $\phi_{\mathrm{e}}/\pi$ for $H_{\mathrm{ed}}$ at $L_{ij}=0$ (dashed), $H_{\mathrm{ed}}$ at $L_{ij}=1$~nH (solid), and $H_{\mathrm{wh}}$ at $L_{ij}=1$~nH (open circles). (d)--(f) Differences from the exact $L_{ij}=1$~nH result for $\omega_{01}/2\pi$, $\omega_{02}/2\pi$, and $\alpha/2\pi$, respectively: the left axes (hatched, open circles) show the differences between the approximate results of Eq.~\eqref{H_sec} at $L_{ij}=1$~nH and the exact-diagonalization results at $L_{ij}=1$~nH, and the right axes (shaded, dashed) show the differences between the exact-diagonalization results at $L_{ij}=0$ and those at $L_{ij}=1$~nH.}
	\label{fig:fig9}
\end{figure}

With the trace inductances present, the exact solution of the single-qubit Hamiltonian is obtained by exact diagonalization of the full circuit Hamiltonian in generalized coordinates, denoted as $H_{\mathrm{ed}}$ (Sec.~\ref{exact diagonalization}). In Fig.~\ref{fig:fig9} we compare (i) the exact-diagonalization results with trace inductance $L_{ij}=1$~nH and without trace inductance ($L_{ij}=0$), and (ii) the approximate result of Eq.~\eqref{H_sec} at $L_{ij}=1$~nH with the exact-diagonalization result at $L_{ij}=1$~nH; in Eq.~\eqref{H_sec} the ladder operators $\hat{a},\hat{a}^{\dagger}$ are truncated at a Fock-space dimension of $10$. By comparing the exact-diagonalization results with and without the trace inductance, we see that the trace inductance introduces non-negligible corrections to both the qubit transition frequencies (energy levels) and the anharmonicity. On the other hand, the results of Eq.~\eqref{H_sec} at $L_{ij}=1$~nH agree well with the exact-diagonalization results at $L_{ij}=1$~nH over the whole range considered: their deviations are at most about $6.5$~MHz for $\omega_{01}/2\pi$, $4.6$~MHz for $\omega_{02}/2\pi$, and $13$~MHz for $\alpha/2\pi$, so Eq.~\eqref{H_sec} provides a good approximate description. This indicates that, for the parameter regime used in this work, the second-quantized Hamiltonian $H_{\mathrm{wh}}$ with the ladder operators truncated at a Fock-space dimension of $10$ can capture the lower transmon levels reasonably accurately. Therefore, we use the $H_{\mathrm{wh}}$ of Eq.~\eqref{H_sec} as the isolated single-qubit Hamiltonian in the subsequent QuTiP simulation of the two-qubit controlled-Z (CZ) gate, with the same truncation.

\section{\label{qutipsim}QuTiP Simulation of the CZ Gate} \label{app:qutip}

We simulate the CZ gate using QuTiP. The two-qubit Hamiltonian in the harmonic approximation is given by Eq. \ref{H_tq}. The presence of the second-harmonic potential term in the single-qubit Hamiltonian breaks the parity symmetry of the transmon potential, modifies the charge dispersion, induces asymmetric anharmonicity, and gives rise to otherwise forbidden transitions. These effects are included in the present simulation and can be considered in the design of high-fidelity CZ gates.

In the QuTiP simulation, the single-qubit terms in Eq.~\eqref{H_tq} are replaced by the second-harmonic single-qubit Hamiltonians of Eq.~\eqref{H_sec}, while the coupling term in Eq.~\eqref{H_tq} is kept unchanged. The two-qubit Hamiltonian actually used in the simulation is therefore
\begin{equation}
H_{\mathrm{sim}}
= H_{\mathrm{q},1}^{(\mathrm{sec})}
+ H_{\mathrm{q},2}^{(\mathrm{sec})}
+ H_{\mathrm{coup}},
\label{H_sim}
\end{equation}
where $H_{\mathrm{q},i}^{(\mathrm{sec})}$ is given by Eq.~\eqref{H_sec} for qubit $i$, and
\begin{equation}
\begin{split}
H_{\mathrm{coup}}
&= -\frac{M_{\mathrm{eff}}}{\Delta}
\left(\frac{\Phi_0}{2\pi}\right)^2
\theta_{\mathrm{zpf},1}\theta_{\mathrm{zpf},2}
(\hat{a}_1^{\dagger}+\hat{a}_1)(\hat{a}_2^{\dagger}+\hat{a}_2)\\
&= \hbar g\,(\hat{a}_1^{\dagger}+\hat{a}_1)(\hat{a}_2^{\dagger}+\hat{a}_2),
\end{split}
\label{H_coup}
\end{equation}
with $\hat{\theta}_i=\theta_{\mathrm{zpf},i}(\hat{a}_i^{\dagger}+\hat{a}_i)$ and $\theta_{\mathrm{zpf},i}=[2E_{\mathrm{C},i}/E_{\mathrm{J},i}(\phi_{\mathrm{e},i})]^{1/4}$ the zero-point fluctuation of the shifted reduced node flux $\hat{\theta}_i$ in Eq.~\eqref{H_sec}. For each qubit, the Hilbert-space dimension associated with the ladder operators $\hat{a}_i,\hat{a}_{i}^{\dagger}$ is truncated at $10$. With this truncation, the first three energy levels $|0\rangle$, $|1\rangle$, and $|2\rangle$ are well reproduced. For these parameters, the qubit transition frequency $\omega_{01}/2\pi$ is tunable from $4.612$ to $5.789$~GHz. In the basic QuTiP settings, the parameter set is summarized in Table~\ref{tab:params}. Here $M_{1j}=k_{1j}\sqrt{L_{1j}L_3}$ and $M_{2j}=k_{2j}\sqrt{L_{2j}L_4}$ $(j=1,2)$ are the branch mutual inductances, $k_{ij}$ are the magnetic coupling coefficients with maximum $0.7$, $\mu=M_{i2}/M_{i1}=-0.2131$ is the mutual-inductance ratio, and $L_3=L_4=1$~nH.

\begin{table}[htbp]
\centering
\caption{Parameters used in the QuTiP simulation.}
\label{tab:params}
\begin{tabular}{lll}
\hline
Symbol & Value & Description\\
\hline
$E_{\mathrm{C},i}$ & $300~\mathrm{MHz}$ & Charging energy of qubit $i$\\
$L_{\mathrm{J},i1}^{\min}$ & $60~\mathrm{nH}$ & Minimum Josephson inductance of SQUID branch 1 of qubit $i$\\
$L_{\mathrm{J},i2}^{\min}$ & $12~\mathrm{nH}$ & Minimum Josephson inductance of SQUID branch 2 of qubit $i$\\
$\gamma_i$ & $5$ & SQUID asymmetry of qubit $i$\\
$L_{ij}$ & $1~\mathrm{nH}$ & Trace inductance of SQUID\\
$\mu$ & $-0.2131$ & Mutual-inductance ratio\\
$k$ & $0.7$ & Maximum of the magnetic coupling coefficient $k_{ij}$\\
\hline
\end{tabular}
\end{table}

The effective coupling strength is chosen maximal at the lowest point of the spectrum and is turned off at the highest point; the corresponding flux-bias points are $\phi_{\mathrm{e},1}^{(\mathrm{idle})}=0$, $\phi_{\mathrm{e},2}^{(\mathrm{idle})}=0.5\pi$, $\phi_{\mathrm{e},1}^{(\mathrm{CZ})}=0.36508\pi$, and $\phi_{\mathrm{e},2}^{(\mathrm{CZ})}=0.5\pi$.
The CZ-gate protocol is described as follows: the second qubit is biased at the lowest point of the energy spectrum, while the first qubit is frequency-modulated. Specifically, $\phi_{\mathrm{e},2}(t)=\phi_{\mathrm{e},2}^{(\mathrm{low})}=0.5\pi$ is held fixed, and $\phi_{\mathrm{e},1}(t)$ follows the pulse
\begin{equation}
\phi_{\mathrm{e},1}(t)=
\begin{cases}
\phi_{\mathrm{e},1}^{(\mathrm{idle})}, & t<0,\\
\phi_{\mathrm{e},1}^{(\mathrm{idle})}+w_1(t), & 0\le t\le T_{\mathrm{gate}},\\
\phi_{\mathrm{e},1}^{(\mathrm{idle})}, & t>T_{\mathrm{gate}},
\end{cases}
\end{equation}
where $w_1(t)$ is the tanh flat-top pulse with rise/fall time $5$~ns, plateau time $37.5$~ns, total gate time $T_{\mathrm{gate}}=47.5$~ns, and maximum modulation amplitude $0.36508\pi$. The CZ gate condition is reached when the accumulated conditional phase equals $\pi$; residual single-qubit phases are removed by virtual $Z$ gates. The pulse is calibrated by a stepwise (greedy) optimization, with no global search: we first optimize the flux-bias operating point, and then the two pulse parameters.

The full simulation space is spanned by the tensor product of the two ten-dimensional Fock subspaces associated with the ladder operators $\hat{a}_i$ used in Eq.~\eqref{H_sec}. Quantum process tomography (QPT) is performed following the procedure of Ref.~\cite{SM-Nielsen_Chuang_2010}. The logical subspace used for QPT is the four-dimensional Hilbert space spanned by the first two eigenstates of the two isolated qubits, i.e., $\{|0\rangle,|1\rangle\}^{\otimes 2}$. Leakage to higher levels is monitored throughout the pulse. The process matrix is reconstructed in the four-dimensional logical subspace. The process fidelity is evaluated as
\begin{equation}
F_{\mathrm{proc}}=\frac{\mathrm{Tr}\left(\chi_{\mathrm{ideal}}^{\dagger}\chi\right)}{d^2},
\qquad d=4,
\end{equation}
where $\chi$ is the reconstructed process matrix and $\chi_{\mathrm{ideal}}$ is that of the ideal CZ gate. No SPAM errors are included in the ideal QPT. With these parameters and the calibrated pulse, we obtain a $47.5$-ns CZ gate with a process fidelity exceeding $99.99\%$ in the absence of decoherence.

\providecommand{\noopsort}[1]{}\providecommand{\singleletter}[1]{#1}%

\end{document}